\pdfoutput=1
\documentclass[a4paper,UKenglish,cleveref]{lipics-v2021}

\usepackage{tikz}
\usetikzlibrary{arrows.meta,positioning,calc,decorations.pathreplacing}

\hideLIPIcs
\nolinenumbers

\title{Near Optimal Online Bipartite Matching on the Line with Amortized Logarithmic Recourse}

\titlerunning{Near Optimal Online Matching on the Line with Recourse}

\author{Syamantak Das}{Indraprastha Institute of Information Technology Delhi, India}{}{}{}
\author{Sharath Raghvendra}{North Carolina State University, Raleigh, USA}{}{}{}
\author{Ritesh Seth}{Indraprastha Institute of Information Technology Delhi, India}{}{}{}

\authorrunning{S. Das, S. Raghvendra, and R. Seth}

\Copyright{Syamantak Das, Sharath Raghvendra, and Ritesh Seth}



\relatedversion{This is the full version of a paper that appears in the proceedings of the 46th IARCS Annual Conference on Foundations of Software Technology and Theoretical Computer Science (FSTTCS 2026).}

\newcommand{\R}{\mathbb{R}}
\newcommand{\omm}{\textsc{OMM}}
\newcommand{\OPT}{\operatorname{OPT}}
\newcommand{\rec}{\operatorname{rec}}
\newcommand{\spanint}{\operatorname{span}}
\newcommand{\cspan}{\operatorname{cspan}}
\newcommand{\sr}{\operatorname{sr}}
\newcommand{\csr}{\operatorname{csr}}
\newcommand{\comp}{\operatorname{comp}}
\newcommand{\bd}{\operatorname{bd}}
\newcommand{\interior}{\operatorname{int}}
\newcommand{\cl}{\mathrm{close}}
\newcommand{\med}{\mathrm{med}}
\newcommand{\far}{\mathrm{far}}
\newcommand{\eps}{\varepsilon}
\newcommand{\defeq}{\mathrel{:=}}
\newcommand{\bigO}{{\mathcal O}}
\newcommand{\calX}{{\mathcal X}}
\newcommand{\hatn}{\widehat{n}}
\newcommand{\rrm}{\textsc{RRM}}
\newcommand{\RM}{\textsc{RM}}

\newcommand{\srv}{\operatorname{srv}}

\begin{document}
\hypersetup{pdfsubject={Online minimum-cost bipartite matching with recourse on the line}}

\maketitle

\begin{abstract}
We study online minimum-cost bipartite matching with recourse on the line metric. Servers are known in advance, requests arrive online, and after each arrival the algorithm must maintain a matching of all requests to distinct servers. The objective is to minimize the total matching cost, while keeping the number of changes to previously matched requests small.

For general instances on the line, two independent works obtained deterministic constant-competitive algorithms with $O(\log n)$ amortized recourse: Gupta et al.\ [APPROX/RANDOM 2020] achieved a competitive ratio of 3, while Megow and N\"olke [APPROX/RANDOM 2020; Algorithmica 2025] obtained an $O(1)$-competitive guarantee with an unspecified constant. We improve this to a $(1+\varepsilon)$-competitive algorithm, for every fixed $\varepsilon > 0$, while preserving $O((1/\varepsilon)^4\log n)$-amortized recourse. We further construct a family of instances, that show that any online algorithm that maintains optimality requires $\Omega(n)$-amortized recourse.

Our algorithm is a variant of the Robust Matching (RM) framework by Raghvendra [APPROX/RANDOM 2016] - upon the arrival of a new request, the algorithm computes certain minimum-cost augmenting paths and augments the maintained matching along them. The main technical contribution is to show that the total length of the resulting augmenting paths can be bounded by $O(n \log n)$ upon $n$ arrivals,  which, in turn, bounds the total number of recourse.

Conceptually, our result may be viewed as a first step toward a weighted geometric generalization of the seminal work by Bernstein et al.\ [SODA 2018] on online bipartite unweighted matching with replacements. While this work showed that shortest augmenting paths lead to $O(\log^2 n)$ logarithmic recourse in the unweighted replacement model, our result shows that an analogous phenomenon persists in a genuinely metric, weighted setting: carefully chosen augmenting paths can simultaneously deliver near-optimal matching cost and logarithmic recourse.
\end{abstract}

\section{Introduction}

The online minimum-cost bipartite metric matching (\omm) problem is a fundamental paradigm for
assignment decisions under uncertainty. A static set $S$ of $n$ servers in a metric space
$(\calX,d)$ is known in advance, while requests from a set $R$ arrive one by one; an online
algorithm must irrevocably match each arriving request to a free server, paying the distance
between the two. Throughout, we assume $|R| \le |S|$. The efficacy of an algorithm is measured by
its \emph{competitive ratio}: the maximum, over request sequences, of the ratio between the cost of
the matching it maintains and that of an offline optimal matching between the requests that have
arrived so far and the entire server set. Deterministic algorithms are analyzed against an
adversary who knows both the server locations and the algorithm's decisions; an \emph{oblivious}
adversary knows the server locations but not the outcomes of the algorithm's random choices.

For \omm, deterministic algorithms with a tight competitive ratio of $2n-1$ have long been
known~\cite{KalyanasundaramP93,KhullerMV94}. Randomization against an oblivious adversary yields
$\bigO(\log^{3}n)$-competitiveness~\cite{MeyersonNP06}, later improved to
$\bigO(\log^{2}n)$~\cite{BansalBGN14}. Bridging the gap between this bound and the best known lower
bound of $\Omega(\log n)$ remains one of the most fascinating open problems in the area.

A parallel line of work studies \omm{} on specialized metrics, in particular the line, where even this
apparently simple setting yields rich insights. Here a randomized $\bigO(\log n)$-competitive
algorithm~\cite{GuptaL12} and, subsequently, a deterministic one with the same bound~\cite{Raghvendra18} are known.
These bounds are near-optimal: any randomized algorithm is $\Omega(\sqrt{\log n})$-competitive
\cite{PesericoS21}.

Motivated by this $\Omega(\sqrt{\log n})$ barrier, two independent works asked whether
$\bigO(1)$-competitiveness is achievable with bounded \emph{recourse}, i.e.\ if the algorithm may
revoke a few of its past assignments. Both give deterministic algorithms on the line that are
$\bigO(1)$-competitive using $\bigO(n\log n)$ total recourse, i.e.\ $\bigO(\log n)$ amortized
recourse per arrival; the algorithm of~\cite{GuptaKS20} attains a competitive ratio of $3$, while
that of~\cite{MegowN20,MegowN25} achieves an unspecified constant. In addition, \cite{MegowN20}
designs a $(1+\eps)$-competitive algorithm with $\bigO(\eps^{-1.001})$ amortized recourse for the
special case of \emph{alternating} instances, where request and server locations alternate along
the line.

\subsection{Our Contributions}

\begin{theorem}
\label{thm:main}
For every $\eps \in (0,1]$, the online minimum-cost bipartite matching problem on the line admits an
augmenting-path-based deterministic algorithm with competitive ratio $(1+\eps)$ and amortized
recourse $\bigO(\eps^{-4}\log n)$.
\end{theorem}

It is noteworthy that while both the algorithms and the analyses of~\cite{MegowN20,GuptaKS20} are
heavily tailored to the line metric, our algorithm is \emph{metric oblivious}: we exploit properties
of the line only in the recourse analysis. 

Our algorithm is a recourse-aware variant of the simple yet powerful Robust Matching (RM) algorithm
of~\cite{Raghvendra16}, which is known to achieve tight bounds on the line~\cite{Raghvendra18} and
near-tight bounds on $d$-dimensional Euclidean metrics~\cite{NayyarR17}. Its main step is easy to
state. Let $M$ be the matching maintained just before a request $r$ arrives and let $S_F$ be the set
of free servers with respect to $M$. The algorithm selects an \emph{augmenting path} $P$ from $r$ to
some $s \in S_F$ minimizing the following quantity, which we call the \emph{penalized $t$-net cost}
of $P$:
\begin{equation}
\label{eq:net-cost}
\phi_{M}(P) \;=\; t\cdot w(P\setminus M) \;-\; w(P\cap M) \;+\; \theta\cdot |P\setminus M| ,
\end{equation}
where $t>1$ and $\theta>0$ are suitable parameters. It then updates the matching to $M \oplus P$.

We show that for suitable choices of $t$ and $\theta$: (1) the matching $M$ is
$(1+\eps)$-competitive, and (2) the \emph{total length (number of edges) of the augmenting paths}
used over $n$ arrivals is $\bigO(\eps^{-4} n\log n)$. Note that this total length is exactly the total number of reassignments ever performed, i.e.\ the total recourse.

The second property connects our work to that of Bernstein et al.~\cite{BernsteinHR19}
on online maximum (unweighted) bipartite matching, who showed that the \emph{shortest augmenting
path} (SAP) protocol maintains an optimal matching while the total length of all augmenting paths is
$\bigO(n\log^{2}n)$; prior to their work, an $\bigO(n\log n)$ bound for SAP was known only in the
static case. To the best of our knowledge, ours is the first analogous theorem in any non-trivial
\emph{weighted} setting. In the offline world, the influential scaling algorithm of Gabow and
Tarjan~\cite{GabowT89} can be re-interpreted as the augmenting-path rule above with $t=1$ and
$\theta=1$; remarkably, they show that if the optimal cost is $\bigO(n)$, the total length of the
augmenting paths they compute is $\bigO(n\log n)$. To ensure this condition on the optimum, their
algorithm maintains exponentially increasing estimates of it and scales distances accordingly.
Both the ingredients pose significant challenges online. We overcome the first by extending the analysis
framework of Raghvendra~\cite{Raghvendra18} to accommodate the additive term in the net-cost
definition. The second - estimating the optimum - is handled through exponential scaling together
with a partial freezing of past assignments.

Finally, in contrast with~\cite{BernsteinHR19}, we establish, via a family of instances on the line
metric, that it is impossible for any online algorithm to maintain exact optimality by performing a sublinear number of recourse, even amortized and hence approximation is necessary. The entire construction has been deferred to
Section~\ref{sec:lower-bound}. We now give more insight into our techniques.

\subsection{Technical Overview}

Our algorithm runs in \emph{epochs}. Within an epoch, we run the recourse-aware RM algorithm above
with $t = (1+\bigO(\eps))$ and a suitable fixed choice of $\theta$; the choice of $\theta$ is revised across
epochs. The only difference from the original RM algorithm~\cite{Raghvendra16} lies in the definition
of the net cost $\phi_M(P)$ of a path $P$ with respect to the current matching $M$, namely the
additive term $\theta\cdot|P\setminus M|$. This term acts as a \emph{penalty} charged for each
non-matching edge of the augmenting path $P$: if two paths have comparable net costs in the original
sense, our rule forces RM to select the shorter one.

 It is exactly this term that lets us bound the
total \emph{length} of all augmenting paths by their total net cost, and hence bound the recourse.

The second ingredient is an upper bound on the total net cost of all paths computed within an epoch.
Here we follow the duality-based framework of~\cite{Raghvendra18}. Roughly, that analysis
reinterprets RM in a primal-dual framework and, from the request duals, defines \emph{intervals} on
the line, which can be viewed as the regions in which RM searches for a free server for a newly
arrived request. These intervals merge over time into larger ones. They are then grouped into
$\bigO(\log n)$ relevant \emph{levels}, and each request is assigned to exactly one level according to
the length of its search interval. The final piece is to show that the net cost of the requests
restricted to a single level is $\bigO(w(\OPT))$; here $\OPT$ is the offline optimal matching
over all arrivals and $w(\OPT)$ denotes corresponding cost.  This is the only place where our analysis uses
properties of the line metric; the algorithm itself remains metric oblivious.

The remaining bottleneck is removing the assumption that $\theta$ is known. To satisfy the desired
bounds on both cost and recourse, the algorithm needs $\theta = \Theta(\eps W/\hatn)$, where $W$ and
$\hatn$ are constant-factor estimates of the offline optimum and of the number of arriving requests.
The standard remedy is to track the offline optimum - computable in polynomial time via the
Hungarian algorithm~\cite{Kuhn55} - and to increase $W$ geometrically. Whenever the estimate
changes, the obvious fix is to \emph{simulate} all insertions from the very beginning with the new
parameter and then continue. This readily preserves $(1+\eps)$-competitiveness, but a constant
fraction of the requests then incurs additional recourse proportional to the number of epochs, which
can be $\Theta(\log w(\OPT)) =$ $\Theta(\log \Delta)$, where $\Delta$ is the spread of the instance. To
avoid this, we deploy a \emph{freezing procedure}: if a sequence $r_1, r_2, \ldots, r_p$ raises the
offline optimum by a multiplicative factor of $1/\eps$, we freeze the assignments of all requests that
arrived before $r_1$. Freezing blocks servers and could in principle drive up the cost of future
matchings without bound; via a delicate charging argument based on symmetric differences of matchings
together with the triangle inequality, we show that it costs only an additional $(1+\eps)$ factor,
while eliminating the dependence on the spread from the recourse bound.

\subsection{Related Work}
\label{sec:related}

\subparagraph*{Online metric matching.}
\omm was introduced in~\cite{KalyanasundaramP93,KhullerMV94}, which give deterministic
$(2n-1)$-competitive algorithms and a matching lower bound. With randomization, an
$O(\log^{3}n)$-competitive algorithm via random HST embeddings~\cite{MeyersonNP06} was improved to
$O(\log^{2}n)$~\cite{BansalBGN14}; the best known lower bound is $\Omega(\log n)$. Under weaker
adversaries the picture improves sharply: in the random-order model an optimal $2H_n-1+o(1)$ bound
is known~\cite{Raghvendra16,GairingK19}, while under known i.i.d.\ arrivals there is an
$O((\log\log\log n)^{2})$-competitive algorithm, and a $9$-competitive one on line and tree
metrics~\cite{GuptaGPW19}. This stochastic line of work has since been extended to
$O(1)$-competitiveness on $[0,1]^{d}$ for $d\ge3$~\cite{SaberiYY24,YangY25}.

\subparagraph*{\texorpdfstring{\omm{}}{OMM} on the line.}
For doubling metrics (including the line), a randomized $O(\log n)$-competitive algorithm is
known~\cite{GuptaL12}. Deterministically, the state of the art is the Robust Matching (RM)
algorithm~\cite{Raghvendra16}, which is simultaneously optimal in the adversarial and random-order
models. An input-sensitive analysis bounds its ratio by $O(\log^{2}n)$ on the line and
$O(n^{1-1/d}\log^{2}n)$ in $d$-dimensional Euclidean space~\cite{NayyarR17}, and the line bound was
later sharpened to a tight $\Theta(\log n)$~\cite{Raghvendra18}. Beyond the worst case, the natural
greedy algorithm is $O(1)$-competitive on the line when requests and servers are drawn i.i.d.\
uniformly, and $\Theta(\log n)$-competitive in the semi-random model~\cite{BalkanskiFP23}. On the
lower bound side, every randomized algorithm is $\Omega(\sqrt{\log n})$-competitive
\cite{PesericoS21}; in particular, this rules out $O(1)$-competitiveness without recourse.

\subparagraph*{Online matching with recourse.}
For \emph{cardinality} matching, shortest augmenting paths maintain a maximum matching with
$O(n\log^{2}n)$ total reassignments~\cite{BernsteinHR19}. For min-cost matching, recourse was
introduced by two independent works. On the line, \cite{MegowN20,MegowN25} give an
$O(1)$-competitive algorithm with $O(n\log n)$ total reassignments and, for \emph{alternating}
instances only, a $(1+\varepsilon)$-competitive algorithm with $O(\varepsilon^{-1.001})$
reassignments per request; \cite{GuptaKS20} give a $3$-competitive algorithm on the line and an
$O(\log n)$-competitive algorithm on general metrics, both with $O(\log n)$ amortized recourse.
Thus $(1+\varepsilon)$-competitiveness with bounded recourse was previously known only for
alternating instances; our result attains it on arbitrary line instances.

\section{Preliminaries}
\label{sec:prelim}

The server set $S=\{s_1,\ldots,s_n\}\subseteq\R$ is known in advance. Requests $r_1,\ldots,r_n\in\R$ arrive in an adversarial order.
The online matching maintained by the algorithm on the first $i$ requests in the order of arrivals is indicated by $M_i$ and $\OPT_i$ denotes the minimum-cost matching on the same set of requests.
Until Section~\ref{subsec:appendix-coinciding}, the servers are located at pairwise distinct points of $\R$; requests are unrestricted, that is, several requests, or a request and a server, may be located at the same point. Section~\ref{subsec:appendix-coinciding} removes the assumption on the servers.

Metric distances on the line are written as $d(r,s) = |r-s|$, and the total metric cost of any edge set $F$ is denoted by $w(F) = \sum_{e \in F} d(e)$. Cardinalities (such as edge counts or path lengths in terms of elements) are denoted by standard absolute values $|F|$ or $|E(P)|$.
For an interval $I\subseteq\R$, the notation $|I|$ denotes its geometric length on the line. This convention is used throughout the paper: ``cost'' always means a sum of metric distances, while ``length'' is used only for intervals on the real line.

\begin{definition}[Phase]
Phase $i$ is the complete processing of the arriving request $r_i$: the algorithm searches for an augmenting path, updates the dual variables, augments the maintained matching, and thereby possibly reassigns some previous requests.  The matching immediately after phase $i$ is denoted
by $M_i$; before phase $i$ it is $M_{i-1}$.
\end{definition}

After phase $i-1$, the maintained matching $M_{i-1}$ matches exactly the requests $r_1,\ldots,r_{i-1}$.  A server is \emph{free} if it is not matched in the current matching.  An \emph{augmenting path} for the new request $r_i$, with respect to $M_{i-1}$, is a simple alternating path that starts at $r_i$, ends at a server free in $M_{i-1}$, and whose edges alternate between edges outside $M_{i-1}$ and edges inside $M_{i-1}$.  Since $r_i$ and the terminal server are both unmatched, the first and last edges of the path are outside $M_{i-1}$. 
For such a path $P$, define
\[
  q_{M_{i-1}}(P) = |P\setminus M_{i-1}|,
  \qquad
  c(P)\defeq w(P)=\sum_{e\in P}d(e).
\]

An augmenting path has $q_{M_{i-1}}(P)$ non-matching edges, $q_{M_{i-1}}(P)-1$ matching edges, and therefore $2q_{M_{i-1}}(P)-1$ edges in total. When the algorithm augments along $P$, exactly $q_{M_{i-1}}(P)-1$ old requests change servers. Thus, if $P_i$ denotes the augmenting path selected by the algorithm in phase $i$, the recourse of phase $i$, that is, the number of old requests reassigned in order to match $r_i$, is
\begin{equation}\label{eq:recourse-definition}
  \rec_i=q_i-1,
  \qquad q_i = q_{M_{i-1}}(P_i).
\end{equation}

Let $s_i$ be the free server at the other endpoint of $P_i$.  We say that $s_i$ is the server \emph{selected} in phase $i$.  Since an augmentation increases the set of matched servers by exactly one, $s_i$ is never free again.

\section{Recourse Aware RM Algorithm}
\label{sec:rrm}
In this section, we introduce our main algorithm which we will refer to as \textsc{Recourse Aware RM} (\rrm). Throughout this section, we will assume a parameter $\theta >0$. All bounds proved in this section, resulting in Theorem~\ref{thm:fixed-theta} are in terms of $\theta$. In Section~\ref{subsec:dynamic-algorithm}, we show how to use \rrm{} to design a complete online algorithm with suitable dynamic choices of $\theta$. The \rrm{} algorithm is remarkably simple to state and we start off with that. In Section~\ref{sec:primal-dual}, we give an alternate interpretation of the \rrm{} algorithm as a primal-dual framework which not only leads to an efficient implementation, but is also crucial in carrying out the cost and recourse analysis.

For a matching $M$ and an augmenting path $P$, define
\begin{equation}\label{eq:phi}
  \phi_M(P)
  \defeq
  t\sum_{e\in P\setminus M}d(e)
  -\sum_{e\in P\cap M}d(e)
  +\theta\,q_M(P).
\end{equation}

\begin{figure}[t]
\centering
\begin{tikzpicture}[x=1.25cm,y=1cm,
  srvM/.style={rectangle,draw=black,fill=black!35,minimum size=6.5pt,inner sep=0pt},
  srvF/.style={rectangle,draw=black,fill=white,minimum size=6.5pt,inner sep=0pt},
  req/.style={circle,draw=black,fill=black,minimum size=5pt,inner sep=0pt}]
  \draw[black!40] (-2.0,0) -- (5.5,0);
  \foreach \x in {-1.5,0,1,2,3,4,5} \draw[black!40] (\x,0.05) -- (\x,-0.05);
  \draw[line width=1.6pt] (1,0) -- (2,0);
  \draw[line width=1.6pt] (3,0) -- (4,0);
  \draw[thick,dashed] (0,0) to[bend left=60] node[above,font=\scriptsize] {$1$} (1,0);
  \draw[thick,dashed] (2,0) to[bend left=60] node[above,font=\scriptsize] {$1$} (3,0);
  \draw[thick,dashed] (4,0) to[bend left=60] node[above,font=\scriptsize] {$1$} (5,0);
  \draw[thick,densely dotted] (0,0) to[bend right=50] node[above,font=\scriptsize] {$1.5$} (-1.5,0);
  \node[srvF] at (-1.5,0) {}; \node[font=\scriptsize,below=3pt] at (-1.5,0) {$f$};
  \node[req] at (0,0) {};     \node[font=\scriptsize,below=3pt] at (0,0) {$r$};
  \node[srvM] at (1,0) {};    \node[font=\scriptsize,below=3pt] at (1,0) {$s'$};
  \node[req] at (2,0) {};     \node[font=\scriptsize,below=3pt] at (2,0) {$r'$};
  \node[srvM] at (3,0) {};    \node[font=\scriptsize,below=3pt] at (3,0) {$s''$};
  \node[req] at (4,0) {};     \node[font=\scriptsize,below=3pt] at (4,0) {$r''$};
  \node[srvF] at (5,0) {};    \node[font=\scriptsize,below=3pt] at (5,0) {$f'$};
\end{tikzpicture}
\caption{The effect of the penalty. A new request $r$ arrives at $0$; the pairs $(r',s')$ and $(r'',s'')$
(thick segments) belong to the current matching $M$, and the servers $f$ and $f'$ are free. The path $P$ to $f'$
(dashed) has net cost $w(P\setminus M)-w(P\cap M)=3-2=1$ and reassigns $r'$ and $r''$; the path $Q=(r,f)$
(dotted) has net cost $1.5$ and reassigns no request. With $t=1$ and $\theta=0$, RM selects $P$. With
$\theta=1/2$, the penalized $t$-net costs~\eqref{eq:net-cost} are $\phi_M(P)=3t-1/2$ and $\phi_M(Q)=3t/2+1/2$, so for every
$t\ge1$ the rule selects $Q$. The resulting matching costs $1/2=\theta$ more than $M\oplus P$. }
\label{fig:penalty}
\end{figure}
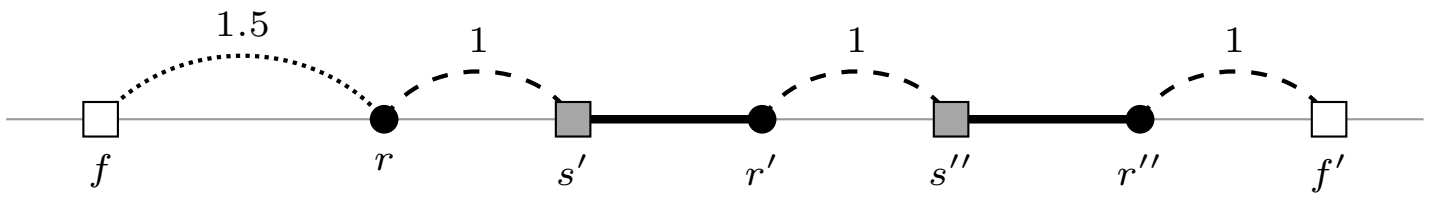

\subparagraph*{Algorithm \texorpdfstring{\rrm}{RRM}.}
Initially $M_0=\emptyset$.  When $r_i$ arrives, choose an augmenting path
\[
  P_i = \arg\min_P \phi_{M_{i-1}}(P)
\]
among all augmenting paths from $r_i$ to a free server, and set
\[
  M_i=M_{i-1}\oplus P_i.
\]
Among paths of equal minimum cost, use a fixed deterministic tie-breaking rule. Figure~\ref{fig:penalty} illustrates the effect of the penalty.

In Section~\ref{sec:rrm-cost-analysis} and Section~\ref{sec:rrm-recourse-analysis}, we are going to establish the following theorem in the context of cost and recourse for some positive fixed value of $\theta$.

\begin{theorem}\label{thm:fixed-theta}
Let $\theta > 0$ be some fixed parameter and $\eps\in(0,1]$.  For any $i \in \{1, \cdots, n\}$, suppose $\OPT_i$ denotes the optimal matching on the set of requests $\{r_1, r_2, \cdots, r_i\}$ and $M_i$ be the online matching maintained by  \rrm{} Algorithm.  Then
\[
  w(M_i)\le t \cdot w(\OPT_i)+i\theta
  \qquad\text{for every }i,
\]
where $t = 1+\eps/16$. Moreover, if $\rec_j$ denotes the recourse of phase $j$, the total recourse is
\[
  \theta \sum_{j=1}^i \rec_j \leq O\left(\eps^{-2} \log (2i)\right) (t \cdot w(\OPT_i)+i\theta).
\]
\end{theorem}

\subsection{Primal-Dual Implementation}
\label{sec:primal-dual}

The matching is accompanied by dual variables $y(v)$ for $v\in S\cup R$.  At the end of phase $i$, they satisfy
\begin{align}
  y(r)+y(s)&\le td(r,s)+\theta &&\text{if }(r,s)\notin M_i,
  \label{eq:dual-unmatched}\\
  y(r)+y(s)&=d(r,s) &&\text{if }(r,s)\in M_i.
  \label{eq:dual-matched} \\
  y(s) &\le 0 && \forall s \in S
  \label{eq:signs}
\end{align}
Further, every free server and every unarrived request has dual value zero. An edge is called \emph{tight} if the corresponding dual inequality \eqref{eq:dual-unmatched} or \eqref{eq:dual-matched} above holds with equality.  Thus a nonmatching edge $(r,s)$ is tight when $y(r)+y(s)=td(r,s)+\theta$, and a matching edge is tight when $y(r)+y(s)=d(r,s)$.  We use the word \emph{eligible} synonymously with tight.
We now define the residual graph used in one phase.

\begin{definition}[Residual Graph and Residual Arcs]
At the start of phase $i$, the residual graph $G_i$ is a weighted directed graph on the currently arrived requests (including $r_i$) together with all servers.  It has two kinds of directed arcs.
\begin{itemize}
\item If $(r,s)\notin M_{i-1}$, then $G_i$ contains the forward residual arc $r\to s$ with reduced cost
\[
  \bar c_i(r,s)=td(r,s)+\theta-y(r)-y(s).
\]
\item If $(r,s)\in M_{i-1}$, then $G_i$ contains the reverse residual arc $s\to r$ with reduced cost
\[
  \bar c_i(s,r)=d(r,s)-y(r)-y(s).
\]
\end{itemize}
A residual path cost is the sum of the reduced costs of its arcs. A directed path in $G_i$ from $r_i$ to a free server is the directed version of an augmenting path for $M_{i-1}$.
\end{definition}

By the dual feasibility conditions, all residual arc costs are nonnegative at the beginning of the phase; matched arcs have reduced cost zero.  The residual cost of a directed augmenting path is exactly equal to its penalized net cost under \eqref{eq:phi}, as the following lemma states.

\begin{lemma}\label{lem:res-phi-relation}
    Let $P$ be any directed augmenting path from $r_i$ to some free server $s$ in $G_i$ and let $\bar c_i(P) = \sum_{e \in P} \bar c_i(e)$. Then we can show,
    \[\phi_{M_{i-1}}(P) = \bar c_i(P).\]
\end{lemma}

\begin{proof}
Write the directed augmenting path as
\[
P=(u_0,v_1,u_1,v_2,\ldots,u_{q-1},v_q),
\]
where $u_0:=r_i$ and $v_q:=s$ is free; the vertices $u_h$ are requests and the vertices $v_h$ are servers. Its nonmatching edges are $(u_{h-1},v_h)$, $1\leq h\leq q$, and its matching edges are $(u_h,v_h)$, $1\leq h<q$. The arcs of $P$ in $G_i$ are the forward arcs $u_{h-1}\to v_h$ and the reverse arcs $v_h\to u_h$. Hence
\[
\begin{aligned}
\bar c_i(P)
&=\sum_{h=1}^{q} \bigl(td(u_{h-1},v_h)+\theta-y(u_{h-1})-y(v_h)\bigr)
+\sum_{h=1}^{q-1}\bigl(d(u_h,v_h)-y(u_h)-y(v_h)\bigr)\\
&=t\,w(P\setminus M_{i-1})+\theta q-y(u_0)-y(v_q)
+w(P\cap M_{i-1})-2\sum_{h=1}^{q-1}\bigl(y(u_h)+y(v_h)\bigr).
\end{aligned}
\]
The request $u_0=r_i$ is new, so $y(u_0)=0$, and the server $v_q$ is free, so $y(v_q)=0$. Moreover, each $(u_h,v_h)\in M_{i-1}$ satisfies $y(u_h)+y(v_h)=d(u_h,v_h)$ by~\eqref{eq:dual-matched}, so the last sum equals $w(P\cap M_{i-1})$. Therefore
\[
\bar c_i(P)= t\,w(P\setminus M_{i-1})-w(P\cap M_{i-1})+\theta q=\phi_{M_{i-1}}(P),
\]
since $q=|P\setminus M_{i-1}|$. This proves the lemma.

\smallskip

\end{proof}

Once the $G_i$ is constructed with all edge weights being non-negative, we apply Dijkstra to find the shortest residual path from $r_i$ to the nearest free server. Let $\rho(v)$ be the shortest residual path cost from $r_i$ to $v$ in $G_i$, and let $D_i=\min\{\rho(s):s\text{ is a free server}\}$.  For vertices with $\rho(v)\le D_i$, update
\[
  y(r)\leftarrow y(r)+D_i-\rho(r),
  \qquad
  y(s)\leftarrow y(s)-D_i+\rho(s),
\]
and leave all other duals unchanged.  This search update preserves nonnegative reduced costs.  Moreover, if $u\to v$ is an arc on a selected shortest residual path from $r_i$ to a terminal free server, then the shortest-path equality
\[
  \rho(v)=\rho(u)+\bar c_i(u,v)
\]
holds.  Substituting this equality into the updated reduced cost ${\bar c}^\prime_i(u,v)$ (say) shows that the updated reduced cost of that particular arc is zero. In particular,
\[
  {\bar c}^\prime_i(u,v) = \bar c_i(u,v) + \rho(u) - \rho(v) = 0
\]
Thus every residual arc on the selected augmenting path becomes tight after the search update.
We augment along $P_i$ and after augmenting, for each newly inserted edge $(r,s)\in P_i\setminus M_{i-1}$, perform the correction
\begin{equation}\label{eq:correction}
  y(r)\leftarrow y(r)-(t-1)d(r,s)-\theta.
\end{equation}

\begin{lemma}\label{lem:pd}
After every phase, \eqref{eq:dual-unmatched}--\eqref{eq:signs} hold. At the end of the search portion of phase $i$, before the correction \eqref{eq:correction}, every edge of $P_i$ is tight and
\begin{equation}\label{eq:root-dual}
  y(r_i)=\phi_{M_{i-1}}(P_i).
\end{equation}
\end{lemma}

\begin{proof}
We prove the invariant in the same order in which one phase of the algorithm is executed.  At the beginning of the phase, all residual arc costs are nonnegative by the induction hypothesis: unmatched arcs have reduced cost $td(r,s)+\theta-y(r)-y(s)$ and matched reverse arcs have reduced cost $d(r,s)-y(r)-y(s)=0$.

First consider the Dijkstra search update.  Let $\rho(v)$ be the shortest residual path cost from the new request $r_i$ to $v$, and let $D_i$ be the minimum such cost over free servers.  Only vertices with $\rho(v)\le D_i$ are changed.  For an unmatched residual arc $r\to s$, the new reduced cost is
\[
  \bigl(td(r,s)+\theta-y(r)-y(s)\bigr)+\rho(r)-\rho(s),
\]
whenever both endpoints are updated; if only $r$ is updated, the new reduced cost is $\bar c_i(r,s)+\rho(r)-D_i\ge\rho(s)-D_i>0$; if only $s$ is updated, it increases.  By the shortest-path inequality in the residual graph, $\rho(s)\le \rho(r)+\bar c_i(r,s)$, so this new reduced cost is nonnegative.  Hence all inequalities for unmatched edges remain feasible.

Now consider a matched edge $(r,s)\in M_{i-1}$.  Its residual arc is $s\to r$ and has reduced cost zero.  The only incoming residual arc of an old matched request $r$ is the zero-cost arc from its matched server $s$. Hence $\rho(r)=\rho(s)$.  Thus the search update either leaves both endpoints unchanged or increases $y(r)$ and decreases $y(s)$ by the same amount.  Consequently the equality $y(r)+y(s)=d(r,s)$ is preserved for all old matched edges during the search.  We also record explicitly why the arcs of the selected augmenting path are tight.  Let $u\to v$ be such an arc.  Since the path is a shortest residual path, its prefixes are shortest, and therefore
\[
  \rho(v)=\rho(u)+\bar c_i(u,v).
\]
If $u\to v$ is an unmatched arc $r\to s$, its reduced cost after the update is
\[
  \bar c_i(r,s)+\rho(r)-\rho(s)=0.
\]
If $u\to v$ is a matched reverse arc $s\to r$, then $\bar c_i(s,r)=0$ before the update and the same equality gives
\[
  \bar c_i(s,r)+\rho(s)-\rho(r)=0.
\]
Thus every residual arc on the chosen path has zero reduced cost after the search update.  Translating back to undirected matching edges, each $(r,s)\in P_i\setminus M_{i-1}$ satisfies $y(r)+y(s)=td(r,s)+\theta$, while each $(r,s)\in P_i\cap M_{i-1}$ satisfies $y(r)+y(s)=d(r,s)$.

It remains to check what happens after we augment along $P_i$.  An edge $(r,s)\in P_i\setminus M_{i-1}$ is inserted into the matching.  Just before augmentation it is a tight unmatched edge, so
\[
  y(r)+y(s)=td(r,s)+\theta.
\]
The correction \eqref{eq:correction} subtracts exactly $(t-1)d(r,s)+\theta$ from the request endpoint.  Hence after the correction
\[
  y(r)+y(s)=d(r,s),
\]
which is the required equality for a matched edge.  If an old matched edge is removed, it becomes unmatched.  Its request endpoint is either unchanged or has its dual decreased by a nonnegative amount, and the server endpoint is unchanged in the correction step.  Therefore an equality edge becomes a feasible inequality edge.  All other edges incident to corrected requests also remain feasible because request duals only decrease in the correction step.

The sign conditions are also preserved.  Server duals only decrease during the search and are never changed in the correction step, so $y(s)\le0$.  A free server has $\rho(s)\ge D_i$, so its search update is zero, including when equality holds; the chosen terminal server ceases to be free.  Hence every free server still has dual zero.  For an inserted edge $(r,s)$, the corrected request dual is
\[
  td(r,s)+\theta-y(s)-(t-1)d(r,s)-\theta
  =d(r,s)-y(s)\ge0,
\]
because $y(s)\le0$.  Requests not on the path are not decreased by the correction, and unarrived requests still have dual zero.

Finally, the residual cost of a directed augmenting path telescopes to $\phi_{M_{i-1}}(P)$: the dual contribution of every internal matched vertex appears once with a plus sign and once with a minus sign, and both endpoints $r_i$ and the terminal free server have dual value zero before the search.  Formally, let $P$ be a path,
\[
P=(r_0,s_1,r_1,s_2,\ldots,r_{q-1},s_q)
\]
be any directed augmenting path, where $s_q:=s$ is free and $r_0:=r_i$. Its nonmatching edges are $(r_{j-1},s_j)$, $1\leq j\leq q$, and its matching edges are $(r_j,s_j)$, $1\leq j<q$. At the beginning of phase $i$, every reverse arc corresponding to a matching edge has reduced cost zero. Hence
\[
\begin{aligned}
\bar c_i(P)
&=\sum_{j=1}^{q} \bigl(td(r_{j-1},s_j)+\theta-y(r_{j-1})-y(s_j)\bigr)\\
&=tw(P\setminus M_{i-1})+\theta q
-y(r_i)-y(s_q)
-\sum_{j=1}^{q-1}\bigl(y(r_j)+y(s_j)\bigr).
\end{aligned}
\]
Since $r_i$ is new and $s_q$ is free, $y(r_i)=y(s_q)=0$. Moreover, each $(r_j,s_j)\in M_{i-1}$ satisfies
\[
y(r_j)+y(s_j)=d(r_j,s_j).
\]
Therefore
\[
\bar c_i(P)= tw(P\setminus M_{i-1})-w(P\cap M_{i-1})
+\theta q=\phi_{M_{i-1}}(P).
\]
Thus $D_i=\phi_{M_{i-1}}(P_i)$, since $P_i$ is a shortest residual path to a free server. Finally, $\rho(r_i)=0$, so the search update sets
\[
y(r_i)=D_i-\rho(r_i)=\phi_{M_{i-1}}(P_i),
\]
which proves~\eqref{eq:root-dual}.
\end{proof}

\subsection{Cost analysis}
\label{sec:rrm-cost-analysis}

\begin{lemma}\label{lem:cost}
For every phase $i$,
\[
  w(M_i)\le t \cdot w(\OPT_i)+i\theta.
\]
\end{lemma}

\begin{proof}
We prove the claim by comparing the dual objective defined by the maintained matching $M_i$ with an offline optimal for the same prefix.  Let $R_i=\{r_1,\ldots,r_i\}$, and let $T_i^M\subseteq S$ be the set of servers matched by $M_i$.

By Lemma~\ref{lem:pd}, every edge $(r,s)\in M_i$ satisfies $y(r)+y(s)=d(r,s)$.  Therefore
\[
\begin{aligned}
  w(M_i)
  &=\sum_{(r,s)\in M_i}d(r,s)  \\
  &=\sum_{(r,s)\in M_i}\bigl(y(r)+y(s)\bigr) \\
  &=\sum_{r\in R_i}y(r)+\sum_{s\in T_i^M}y(s).
\end{aligned}
\]
Every server outside $T_i^M$ is free after phase $i$, and every free server has dual value zero.  Hence
\[
  \sum_{s\in T_i^M}y(s)=\sum_{s\in S}y(s),
\]
and so
\begin{equation}\label{eq:cost-dual-all-servers}
  w(M_i)=\sum_{r\in R_i}y(r)+\sum_{s\in S}y(s).
\end{equation}
Now let $T_i^O$ be the set of servers used by $\OPT_i$.  Since server duals are nonpositive,
\[
  \sum_{s\in S}y(s)
  =\sum_{s\in T_i^O}y(s)+\sum_{s\in S\setminus T_i^O}y(s)
  \le \sum_{s\in T_i^O}y(s).
\]
Substituting this into \eqref{eq:cost-dual-all-servers} gives
\begin{equation}\label{eq:cost-dual-prefix-opt-servers}
  w(M_i)
  \le
  \sum_{r\in R_i}y(r)+\sum_{s\in T_i^O}y(s).
\end{equation}
The two sums on the right contain exactly the endpoints of the edges of $\OPT_i$.  Grouping them edge by edge,
\[
  \sum_{r\in R_i}y(r)+\sum_{s\in T_i^O}y(s)
  =\sum_{(r,s)\in \OPT_i}\bigl(y(r)+y(s)\bigr).
\]
For every edge $(r,s)$, \rrm{} maintains  feasibility conditions \eqref{eq:dual-unmatched} and \eqref{eq:dual-matched}.
Since $t>1$ and $\theta > 0$, any edge $(r,s)$ satisfies $d(r,s)\le td(r,s)+\theta$.  Thus for every edge of $\OPT_i$,
\[
  y(r)+y(s)\le td(r,s)+\theta.
\]
Summing over the $i$ edges of $\OPT_i$ yields
\[
\begin{aligned}
  w(M_i)
  &\le \sum_{(r,s)\in \OPT_i}\bigl(td(r,s)+\theta\bigr) \\
  &=t \cdot w(\OPT_i)+i\theta
\end{aligned}
\]
This proves the prefix additive bound.
\end{proof}

Note that we are not using  metric property anywhere for this part of the proof. The main Lemma holds for any non-negative costs on the edges. We next move on to bound the recourse.

\subsection{Recourse analysis}
\label{sec:rrm-recourse-analysis}

In this section, we bound the total recourse of \rrm. More specifically, we bound the total length  of all augmenting paths selected by \rrm.
Recall that in phase $i$, $q_i$ is the number of non-matching edges on the selected augmenting path and the actual recourse for this phase is
$\rec_i=q_i-1$.
Define $\phi_i := \phi_{M_{i-1}}(P_i)$;
$
\psi_i=\phi_i-\theta$ and
$
\Psi=\sum_{j=1}^{i}\psi_j.
$
We will show that $\theta\sum_{j=1}^{i}\rec_j\le \Psi$ in Corollary~\ref{cor:global-accounting}, and then use the geometry of the line to establish the upper bound
\[
\Psi \leq O(\eps^{-2}\log (2n)) (t \cdot w(\OPT_i)+i\theta).
\]

We begin with the only purely algebraic part of the recourse proof.
The identity below in Lemma~\ref{lem:master} decomposes the adjusted net cost of this operation into three visible quantities: change in matching cost, metric cost of the whole path, and the penalty paid for old requests that are actually reassigned.

\begin{lemma}\label{lem:master}
For every phase $i$,
\[
  \psi_i
  =\frac{t+1}{2}\bigl(w(M_i)-w(M_{i-1})\bigr)
   +\frac{t-1}{2}c(P_i)
   +\theta(q_i-1).
\]
Moreover, $\psi_i\ge0$.
\end{lemma}

\begin{proof}
Let $\Delta_i = w(M_i)-w(M_{i-1}) = w(P_i \setminus M_{i-1}) - w(P_i \cap M_{i-1})$.  Since $c(P_i) = w(P_i \setminus M_{i-1}) + w(P_i \cap M_{i-1})$, we can rewrite  as,
\[
  w(P_i \setminus M_{i-1}) = \frac{c(P_i)+\Delta_i}{2},\qquad
  w(P_i \cap M_{i-1}) =\frac{c(P_i)-\Delta_i}{2}.
\]
Therefore
\[
  t w(P_i \setminus M_{i-1}) - w(P_i \cap M_{i-1}) = \frac{tc(P_i)+t\Delta_i}{2} - \frac{c(P_i)-\Delta_i}{2} = \frac{t+1}{2}\Delta_i+\frac{t-1}{2}c(P_i).
\]
The path has $q_i$ nonmatching edges, so $\phi_{M_{i-1}}(P_i)=t w(P_i \setminus M_{i-1}) - w(P_i \cap M_{i-1})+\theta q_i$.  Subtracting one copy of $\theta$ gives the identity.

For nonnegativity, the first residual arc $r_i\to s$ of any augmenting path has reduced cost
\[
  td(r_i,s)+\theta-y(r_i)-y(s)\ge\theta,
\]
because $y(r_i)=0$ before the search and $y(s)\le0$. All remaining residual arcs have nonnegative reduced cost. By Lemma~\ref{lem:res-phi-relation}, $\phi_i\ge\theta$, and hence $\psi_i=\phi_i-\theta\ge0$.
\end{proof}

Summing the identity of Lemma~\ref{lem:master} over all phases telescopes the matching-cost term.

\begin{corollary}\label{cor:global-accounting}
\begin{equation}\label{eq:global-accounting}
  \Psi
  =\frac{t+1}{2}w(M_i)
   +\frac{t-1}{2}\sum_{j=1}^ic(P_j)
   +\theta\sum_{j=1}^i\rec_j.
\end{equation}
In particular,
\begin{equation}\label{eq:rec-from-psi}
  \theta\sum_{j=1}^i\rec_j\le\Psi,
  \qquad
  \frac{t-1}{2}\sum_{j=1}^ic(P_j)\le\Psi .
\end{equation}
\end{corollary}

Thus it remains to prove $\Psi \leq O(\eps^{-2}\log (2n))(t \cdot w(\OPT_i) + i\theta)$.

\subsubsection{Bounding \texorpdfstring{$\Psi$}{Psi} on the Line}
\label{sec:line-net-cost}
This part of the proof essentially follows the framework in~\cite{Raghvendra18} but adjusted with respect to $\theta$. For any request $r_i$, consider the interval $[r_i,s_i]$, where $s_i$ is the free server reached by $P_i$. We call such an interval an \emph{anchor interval}. This interval records the spatial extent of the search for a free server by $r_i$. For any $i$, the \emph{anchor set} denoted by $A_i$ is defined as:
\[A_i = \{[r_j, s_j]: 1 \leq j \leq i\}.\]

Now, we partition the set of  augmenting paths chosen by the algorithm and the anchor set, into two categories. We call $P_i$ \emph{short} if
\[
  c(P_i)\le \frac{4}{t-1}\psi_i,
\]
and \emph{long} otherwise. Let $H \subseteq \{1, \cdots, i\}$ such that for any $j\in H$; $P_j$ is short and let $L = \{1, \cdots, i\} \setminus H$. Further, let $A_H$ and $A_L$ be the anchor intervals corresponding to short and long augmenting paths. 

\begin{lemma}\label{lem:short-edge-reduction}
Let $w(A_H)$ and $w(A_L)$ denotes the total length of all intervals in $A_H$ and $A_L$ respectively. Then,
\[
  \Psi\le 2t\,w(A_H).
\]
Moreover,
\[
  w(A_L)\le \frac{3t+1}{t-1}\,w(A_H).
\]
\end{lemma}

\begin{proof}
We first show that the adjusted net cost of long phases is paid for by short phases. Corollary~\ref{cor:global-accounting} gives,
\[
  \Psi \ge \frac{t-1}{2}\sum_{j=1}^i c(P_j) \ge \frac{t-1}{2}\sum_{j \in L} c(P_j) \implies \sum_{j \in H} \psi_j + \sum_{j \in L} \psi_j \ge \frac{t-1}{2}\sum_{j \in L} c(P_j).
\]
If $P_i$ is long, then by definition
\[
  c(P_i)>\frac{4}{t-1}\psi_i,
  \qquad\text{or equivalently}\qquad
  \psi_i<\frac{t-1}{4}c(P_i).
\]
Substituting the preceding upper bound for long phases into the inequality yields
\[
  \sum_{j \in H} \psi_j + \sum_{j \in L} \psi_j \ge 2\sum_{j \in L} \psi_j \implies \sum_{i\in H}\psi_i \ge \sum_{i\in L}\psi_i .
\]
For a short phase $i$, the edge $(r_i,s_i)$ is itself a feasible augmenting path candidate from $r_i$ to the free server $s_i$.  Hence minimality
of $P_i$ gives
\[
  \phi_{M_{i-1}}(P_i)\le t|r_i-s_i|+\theta,
  \qquad\text{and therefore}\qquad
  \psi_i\le t|r_i-s_i|.
\]
Thus
\[
  \Psi
  =\sum_{i\in H}\psi_i+\sum_{i\in L}\psi_i
  \le 2\sum_{i\in H}\psi_i
  \le 2t\sum_{i\in H}|r_i-s_i|
  =2t\,w(A_H).
\]
It remains to compare long and short anchor cost. For that we rearrange the last inequality and apply Corollary~\ref{cor:global-accounting},
\[
  w(A_H) \ge \frac{\Psi}{2t} \ge \frac{t-1}{4t} \sum_{j=1}^i c (P_j).
\]
By  triangle inequality, for any interval $[r_j, s_j] \in A_i$; $c(P_j)$ is an upper bound on the length of  interval $[r_j,s_j]$. Thus
\[
  w(A_H)\ge \frac{t-1}{4t} \sum_{j=1}^i c (P_j) \ge \frac{t-1}{4t}[w(A_H) + w(A_L)].
\]
Consequently
\[
  w(A_L)=[w(A_H) + w(A_L)] - w(A_H)
  \le\left(\frac{4t}{t-1}-1\right)w(A_H)
  =\frac{3t+1}{t-1}w(A_H).
\]
\end{proof}

The first inequality says that the entire adjusted net cost can be charged to short anchor edges.  The second says that long anchor edges cannot dominate the short ones.  Hence all remaining work is to prove the geometric estimate $w(A_H) \leq O(\eps^{-2}\log (2n))(t \cdot w(\OPT_i) + i\theta)$.

\subsubsection{Line Geometry and Levels}
\label{sec:line-overview}

At this point the proof becomes line-specific.  The role of the following structure is to explain why the anchor intervals behave like a laminar family of intervals.  This is the same broad strategy as the line analysis of robust matching~\cite{Raghvendra18}, but the penalty forces one important change: all dual spans must be shifted inward by $\theta/t$.

Specifically, if $\bar y_i(r)$ is the maximum dual value assigned to request $r$ up to phase
$i$, define
\[
  \spanint(r,i)=
  \left(r-\frac{\bar y_i(r)}{t}+\frac{\theta}{t},
        r+\frac{\bar y_i(r)}{t}-\frac{\theta}{t}\right).
\]

For any phase $i$, we take the closed spans of the request vertices reached by the residual search of $r_i$. Their union is a single closed interval; its interior is the \emph{search interval} of that phase denoted by $\sr(r_i)$.  The \emph{cumulative search region} denoted by $\csr_i$ is the union of all search intervals seen so far, that is, $\csr_i = \bigcup_{j=1}^i \sr(r_j)$.  The purpose of these intervals is to separate the line into independent pieces. If two such intervals are disjoint, then every currently relevant matching edge lies entirely inside one of them, and no edge crosses from one interval to the other. This locality lets us analyze the matching inside each interval separately and then add the resulting bounds. Lemma~\ref{lem:line-search-summary} at the end of Section~\ref{app:interval-geometry} records some useful interval properties. Its proof adapts the RM interval-growth argument on the line, using the penalized constraint $y(r)+y(s)\le t|r-s|+\theta$.

We next group the intervals by their size. Let $|C|$ denote the length of an interval $C \in \sigma_j$, $j\le i$, where $i$ is the final prefix under consideration, and put $Z=t\cdot w(\OPT_i)+i\theta$; this value of $Z$ is used for all phases $j\le i$. We say that $C$ has level $0$ if $|C|<(1+\delta)Z/i$, and, for an integer $k\ge 1$, that $C$ has level $k$ if
\[
(1+\delta)^k\frac{Z}{i}
\le |C| <
(1+\delta)^{k+1}\frac{Z}{i},
\]
where $\delta=\Theta(\eps)$. Thus two intervals at the same positive level have comparable lengths. We can show that the number of relevant levels is $K=O(\eps^{-1}\log (2n))$ (See Corollary~\ref{cor:levels} in Section~\ref{app:level-proofs}).

We call a level-$k$ component maximal if it is not strictly contained in any later cumulative search-region component of the same level. By the laminarity of cumulative search regions (Lemma~\ref{lem:cumulative}(iii) in Section~\ref{app:interval-geometry}), distinct maximal level-$k$ components are pairwise disjoint.
Hence the anchor intervals contained in different maximal level-$k$ intervals can be charged separately. Now fix one such interval $C=(a,b)$, and write $\Delta=b-a$. The relevant anchors  have their request endpoints in or near $C$, while their server endpoints lie close to one of the two boundary points $a$ and $b$. More precisely,  Lemma~\ref{lem:level-geometry} in Section~\ref{app:well-seperated-geometry} shows that these anchors form a \emph{well-separated instance}: requests lie in the window $[a-\delta\Delta,b+\delta\Delta]$, and servers lie near the boundary neighborhoods
\[
[a-\delta\Delta,a+\delta\Delta]
\qquad\text{and}\qquad
[b-\delta\Delta,b+\delta\Delta].
\]
An anchor interval whose endpoints are near opposite boundary neighborhoods has cost at least $(1-2\delta)\Delta$.  Lemma~\ref{lem:level-geometry} shows that every such anchor must be in $A_L$.
Therefore, among short anchors, only the anchors whose endpoints stay near the same boundary neighborhood, or near the middle transition region, remain to be charged. The standard well-separated matching bound on the line controls the total cost of these remaining short anchors in terms of the optimum cost inside $C$. Summing this bound over all maximal intervals and all levels gives Lemma~\ref{lem:short-anchor-bound} in Section~\ref{app:short-anchor-full}.

\subsubsection{Search Intervals on the Line}\label{app:interval-geometry}

The following construction is a shifted version of the search-interval machinery in RM's analysis~\cite{Raghvendra18} for the line.
During the Dijkstra search in phase $i$, let $B_i$ be the requests reached by the search, that is, those with shortest residual distance $\rho(r)\le D_i$, where $D_i$ is the minimum residual distance to a free server. We include vertices at distance exactly $D_i$; their dual update is zero.  For an arrived request $r$, let $\bar y_i(r)$ be the largest value ever assigned to $y(r)$ at the end of a search step, before the augmentation correction, during the first $i$ phases.  Define
\begin{align}
  &\spanint(r,i)
  =
  \left(
    r-\frac{\bar y_i(r)-\theta}{t},
    r+\frac{\bar y_i(r)-\theta}{t}
  \right),\label{eq:span}\\
  &\cspan(r,i)
  =\left[
    r-\frac{\bar y_i(r)-\theta}{t},
    r+\frac{\bar y_i(r)-\theta}{t}
  \right].
\end{align}
Every arrived request has $\bar y_i(r)\ge\theta$: in its arrival phase, its search dual equals the selected path's net cost, which is at least $\theta$ by Lemma~\ref{lem:master}. Taking the maximum over later searches preserves this inequality. Thus the radii above are nonnegative. The open span is empty when its radius is zero, whereas its closed counterpart $\cspan(r,i)$ is the singleton $\{r\}$. Let $S^i_F$ be the set of free servers at the beginning of  $i$-th phase.

\begin{lemma}\label{lem:span}
In any phase $i$:
\begin{enumerate}[(i)]
\item no free server at the start of phase $i$ lies in $\spanint(r,i)$ for any arrived request $r$, formally $S^i_F \cap \spanint(r,i) = \emptyset$;
\item if $(r,s)$ is eligible at the end of the search in phase $i$, then $s\in\cspan(r,i)$ and the segment $[r,s]$ is contained in $\cspan(r,i)$.
\end{enumerate}
\end{lemma}

\begin{proof}
We prove the two statements separately.

(i) Suppose, for contradiction, that a server $s$ which is free at the start of phase $i$ lies in $\spanint(r,i)$.  By the definition of the open span,
\[
  |r-s|<\frac{\bar y_i(r)-\theta}{t},
\]
or equivalently
\[
  \bar y_i(r)>t|r-s|+\theta.
\]
Let $j\le i$ be a phase in which the maximum $\bar y_i(r)$ was attained for $r$.  A server that is free at the start of phase $i$ was also free at all earlier phases, since the algorithm only increases the set of matched servers.  Thus $s$ was free in phase $j$, and by the invariant its dual value at that time was zero.  Feasibility of the unmatched edge $(r,s)$ in phase $j$ gives
\[
  \bar y_i(r)+0\le t|r-s|+\theta,
\]
contradicting the previous strict inequality.  Hence no such free server can be inside the span.

(ii) Let $(r,s)$ be eligible at the end of the search in phase $i$.  If it is an unmatched eligible edge, eligibility means
\[
  y(r)+y(s)=t|r-s|+\theta.
\]
Since server duals are nonpositive, $y(s)\le0$, so
$y(r)\ge t|r-s|+\theta$.  Because $\bar y_i(r)$ is the maximum search dual value attained by $r$ up to phase $i$, we have
\[
  \bar y_i(r)\ge y(r)
  \ge t|r-s|+\theta.
\]
This is equivalent to
$|r-s|\le(\bar y_i(r)-\theta)/t$, so $s$ belongs to the closed span centered at
$r$.

If $(r,s)$ is a matched eligible edge at the end of the search, look at the most recent phase $h$ in which this edge entered the matching.  Immediately before the augmentation in phase $h$, the edge was an unmatched tight edge on the selected augmenting path.  The argument from the previous paragraph applied at phase $h$ gives $\bar y_i(r)\ge \bar y_h(r)\ge t|r-s|+\theta$.  Thus $s\in\cspan(r,i)$ again. Since the closed span is an interval centered at $r$, once it contains $s$ it contains the entire segment between $r$ and $s$.
\end{proof}

\begin{lemma}\label{lem:search-interval}
The union $J_i\defeq\bigcup_{r\in B_i}\cspan(r,i)$ is a single closed interval. Define
\[
  \sr(r_i)\defeq\interior(J_i).
\]
Every edge of the alternating search tree lies in $J_i$, no server free at the start of phase $i$ lies in $\sr(r_i)$, and $s_i\in\bd(J_i)$. If $J_i$ has positive length, then $J_i=\overline{\sr(r_i)}$; otherwise $J_i=\{r_i\}=\{s_i\}$.
\end{lemma}

\begin{proof}
The search tree is an alternating tree rooted at $r_i$.  Every request in $B_i$ is connected to the root through a sequence of eligible edges.  We show that the closed spans of these requests touch one another along this tree.

Consider two consecutive request vertices in the tree, say $r$ and $r'$, with a server $s$ between them.  One of the two incident edges is a matched edge and the other is an unmatched eligible edge; both are eligible at the end of the search.  By Lemma~\ref{lem:span}, the server $s$ belongs to the closed span of the request incident to each of these edges.  Hence the two closed spans intersect. Walking from the root to any request in the tree, we see that all closed spans $\cspan(r,i)$ for $r\in B_i$ form one connected union.  A connected union of closed intervals on the line is a closed interval.

Every tree edge is contained in a closed span by Lemma~\ref{lem:span}(ii), and hence in $J_i$. We now exclude a server $f$ that is free at the start of phase $i$ from the interior of $J_i$. By Lemma~\ref{lem:span}(i), $f$ lies in the interior of none of the individual spans. If it were interior to their connected union, some spans would extend to its left and others to its right. Along a tree path connecting such spans, two consecutive spans must meet at $f$ without extending across it. Their intersection is then $\{f\}$, so their common intermediate server has coordinate $f$. The same conclusion holds if a singleton span at $f$ occurs on this tree path. This intermediate server is matched, contradicting the distinct server coordinates in $S\subseteq\R$, since $f$ is free.

The terminal server $s_i$ is free before the augmentation and belongs to $J_i$ by Lemma~\ref{lem:span}(ii). It therefore lies on $\bd(J_i)$. If $J_i$ has zero length, it contains both $r_i$ and $s_i$, so $J_i=\{r_i\}=\{s_i\}$. Conversely, if a free server is located at $r_i$, the direct path to it has residual cost $\theta$. Every other first arc has cost $td(r_i,s)+\theta-y(s)>\theta$, because its server has a distinct coordinate and $y(s)\le0$. Hence $\rho(v)>\theta$ for every vertex $v$ other than $r_i$ and this free server, so $D_i=\theta$, the direct edge is the unique shortest residual path to a free server, and $B_i=\{r_i\}$. Since $\bar y_i(r_i)=D_i=\theta$, the radius $(\bar y_i(r_i)-\theta)/t$ of $r_i$ is zero.  Consequently no old request is reached, the root's shifted radius is zero, and $J_i=\{r_i\}$.
\end{proof}

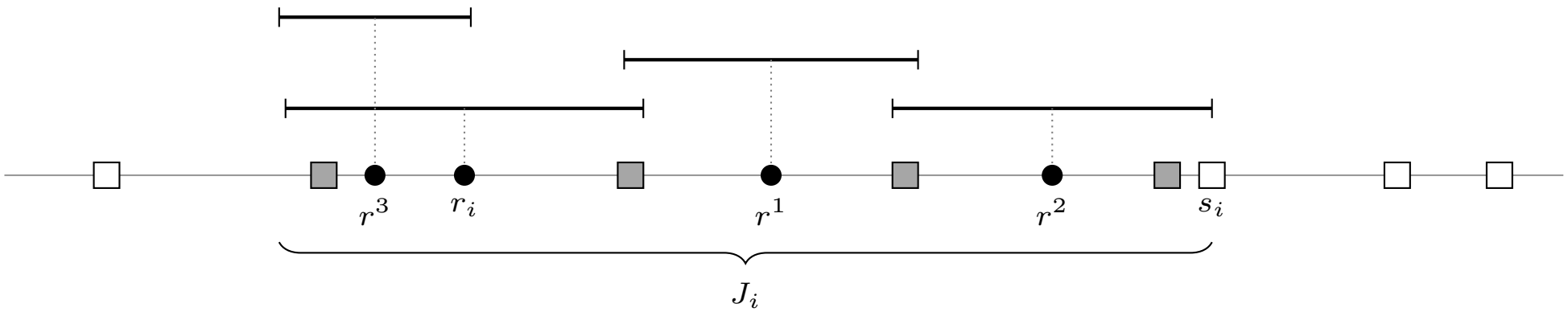
\begin{figure}[t]
\centering
\begin{tikzpicture}[x=1.05cm,y=1cm,
  srvM/.style={rectangle,draw=black,fill=black!35,minimum size=6pt,inner sep=0pt},
  srvF/.style={rectangle,draw=black,fill=white,minimum size=6pt,inner sep=0pt},
  req/.style={circle,draw=black,fill=black,minimum size=4.5pt,inner sep=0pt}]
  \draw[black!40] (-0.6,0) -- (11.6,0);
  \foreach \c/\rad/\h/\lab in {3.0/1.4/0.55/{r_i},5.4/1.15/0.95/{r^1},7.6/1.25/0.55/{r^2},2.3/0.75/1.3/{r^3}}{
     \draw[thick] (\c-\rad,\h) -- (\c+\rad,\h);
     \draw (\c-\rad,\h-0.08) -- (\c-\rad,\h+0.08);
     \draw (\c+\rad,\h-0.08) -- (\c+\rad,\h+0.08);
     \draw[densely dotted,black!50] (\c,0) -- (\c,\h);
     \node[req] at (\c,0) {};
     \node[font=\scriptsize,below=2pt] at (\c,0) {$\lab$};}
  \foreach \x in {1.9,4.3,6.45,8.5} \node[srvM] at (\x,0) {};
  \node[srvF] at (8.85,0) {};
  \node[font=\scriptsize,below=2pt] at (8.85,0) {$s_i$};
  \foreach \x in {0.2,10.3,11.1} \node[srvF] at (\x,0) {};
  \draw[decorate,decoration={brace,amplitude=5pt,mirror}] (1.55,-0.55) -- (8.85,-0.55)
     node[midway,below=6pt,font=\scriptsize] {$J_i$};
\end{tikzpicture}
\caption{The search interval of a phase $i$. Dots are the reached requests of $B_i$, and the horizontal
bars above them are their closed spans $\cspan(r,i)$; consecutive spans along a shortest residual path from $r_i$ meet at
a matched server (gray). By Lemma~\ref{lem:search-interval}, the union $J_i$ is a closed interval, no
free server (white) lies in its interior $\sr(r_i)$, and the selected free server $s_i$ is an
endpoint of $J_i$. }
\label{fig:search-interval}
\end{figure}

Now, we define the cumulative search region
\[
  \csr_i\defeq\bigcup_{j=1}^i\sr(r_j),
\]
Every search interval is open. Hence adding $\sr(r_i)$ to $\csr_{i-1}$ merges $\sr(r_i)$ and the components of $\csr_{i-1}$ that it meets into a single component and leaves all other components unchanged; if $\sr(r_i)$ is empty, then $\csr_i=\csr_{i-1}$. 
Let $\sigma_i$ contain the open connected components of $\csr_i$. We also retain singleton records for zero-length anchors: such a record consists of its point together with its matched request and server, and remains separate until that point belongs to a later open search interval. At that time it is absorbed into the resulting positive-length component. An unabsorbed singleton has length and level zero.

Each record carries the request and server vertices of its matching restriction. A positive-length record contains its matching segments and anchors in its closure; boundary servers are assigned to the record in which their anchor was born, and this assignment passes to its successors. Thus membership refers to vertex identities and the matching at the stated phase, rather than coordinate containment alone. In particular, distinct requests at the same coordinate are distinct vertices.

\begin{lemma}\label{lem:cumulative}
After phase $i$:
\begin{enumerate}[(i)]
\item every edge of $M_i$ and every interval of $A_i$ is contained in the closure of one component record $C\in\sigma_i$;
\item no free server lies in $\csr_i$;
\item if $C\in\sigma_j$ and $C'\in\sigma_i$ with $j<i$, then either $C\cap C'=\varnothing$ or $C\subseteq C'$.
\end{enumerate}
\end{lemma}

\begin{proof}
We argue by induction on the phase number.  Before any request arrives the claims are vacuous.  Suppose they hold after phase $i-1$, and process $r_i$.

For (i), the new augmenting path $P_i$ lies in the closure of the search interval $\sr(r_i)$ by Lemma~\ref{lem:search-interval}.  Every inserted matching edge lies on this path, and every deleted matching edge was already contained in an old component by the induction hypothesis.  The new component of $\csr_i$ is obtained by taking $\sr(r_i)$ together with all old components it intersects; therefore all affected matching edges remain inside the closure of one new component.  The anchor interval $[r_i,s_i]$ also lies in the closure of $\sr(r_i)$, because $r_i$ belongs to its closed union and $s_i$ is on its boundary. In the singleton case, the direct zero-cost matched pair is recorded separately as above. All unaffected edges retain their records. A positive-cost matched edge has its request strictly inside its component: when the edge was inserted, Lemma~\ref{lem:span}(ii) placed it in a request span of positive radius. A zero-cost pair at a boundary remains a singleton until that point enters an open search interval. If an augmentation changes this pair, the old request must have an eligible forward edge to a different server. Distinct server coordinates and Lemma~\ref{lem:span}(ii) then give it a positive-radius span, so its point lies in the new search interval and its singleton is absorbed.

Hence all reassignments occur within the records absorbed by this search. Augmentation preserves their old request and selected-server identities, and adds exactly the new request $r_i$ and the terminal free server $s_i$. The new matching restriction and its anchor set therefore have the same endpoint sets, namely the union of the predecessor endpoint sets and these two new vertices.

For (ii), the free servers, which are not in $\csr_{i-1}$ by induction, are also not in the interior of $\sr(r_i)$ by Lemma~\ref{lem:search-interval}.  The chosen server $s_i$ is no longer free after the augmentation.  Hence no server free after phase $i$ lies in $\csr_i$.

For (iii), note that cumulative search regions only grow; that is, each phase adds a single interval to the previous region.  On the line, adding an interval either leaves an old connected component unchanged or merges a consecutive block of old components into one larger component.  Thus a component from an earlier phase is either disjoint from a later component or contained in it.
\end{proof}

\begin{lemma}\label{lem:span-contained}
Let $C$ be a component of $\sigma_i$, and let $r$ be an arrived request lying in $C$.  Then
\[
  \spanint(r,i)\subseteq C .
\]
Further, for any server $s$, if $s\notin C$, then $s\notin\spanint(r,i)$.
\end{lemma}

\begin{proof}
Let $r$ be an arrived request lying in the component $C$ of $\csr_i$.  If the span is empty, the claim is immediate.  Otherwise choose a phase $h\le i$ in which the maximum value $\bar y_i(r)$ was attained.  At the end of the search portion of phase $h$, the request $r$ was in the search tree $B_h$; otherwise its dual value would not have been increased to that maximum.  By definition of the search interval in phase $h$,
\[
  \spanint(r,h)\subseteq \sr(r_h).
\]
The value of the maximum at phase $h$ is the same as $\bar y_i(r)$, so $\spanint(r,h)=\spanint(r,i)$.  Also $\sr(r_h)$ is one of the intervals whose union forms $\csr_i$.  Therefore
\[
  \spanint(r,i)\subseteq \csr_i.
\]

Now, the $\spanint(r,i)$ is an interval centered at $r$, hence it is connected and contains $r$.  The cumulative region $\csr_i$ is a disjoint union of its connected components.  Since the point $r$ lies in the component $C$, every connected subset of $\csr_i$ containing $r$ must be contained in $C$.  Thus $\spanint(r,i)\subseteq C$.  The last statement of this lemma regarding  server $s$ is just the contrapositive; if $s$ is outside $C$, it cannot belong to the span.
\end{proof}

\begin{lemma}\label{lem:selected-boundary}
Let $C_i\in\sigma_i$ be the birth record assigned to the new anchor interval $[r_i,s_i]$.  Then $s_i\in\bd(C_i)$.
\end{lemma}

\begin{proof}
Suppose first that the anchor has positive length. Lemma~\ref{lem:search-interval} places $s_i$ on the boundary of the new search interval and the anchor segment in its closure. Moreover, $s_i$ is free before phase $i$, so Lemma~\ref{lem:cumulative}(ii) gives $s_i\notin\csr_{i-1}$. Since it is also outside the new open interval,
\[
  s_i\notin\csr_{i-1}\cup\sr(r_i)=\csr_i.
\]
The birth component $C_i$ contains the new search interval, and its closure contains the anchor. Hence $s_i\in\overline{C_i}\setminus C_i=\bd(C_i)$.

If the anchor has zero length, Lemma~\ref{lem:search-interval} gives $J_i=\{r_i\}=\{s_i\}$. Its birth record is the singleton $C_i=\{s_i\}$, whose boundary is itself. The claimed boundary relation holds in this case as well.
\end{proof}

For a record $C\in\sigma_h$, let $M_C^h\subseteq M_h$ be its matching restriction after phase $h$. Write $S_C^h$ and $R_C^h$ for the server and request endpoint sets of this matching. The superscript indicates the phase of the snapshot, and the subscript identifies the record. Lemma~\ref{lem:cumulative} shows that these are also the endpoints of the anchors assigned to $C$. Boundary servers belong to their anchor's birth record and its successors. A request arriving later at a coordinate inside $C$ is not a vertex of an earlier snapshot.

\begin{lemma}\label{lem:disjoint-components}
Let $C_1\in\sigma_{i_1},\ldots,C_m\in\sigma_{i_m}$ be pairwise disjoint components, possibly from different phases $i_j\le i$.  Then
\begin{equation}\label{eq:disjoint-components}
  \sum_{j=1}^m w(M_{C_j}^{i_j})\le t \cdot w(\OPT_i)+i\theta.
\end{equation}
\end{lemma}

\begin{proof}
For each $C_j\in\sigma_{i_j}$, copy the dual values after phase $i_j$ on $S^{i_j}_{C_j}\cup R^{i_j}_{C_j}$, and assign zero to every other vertex. Within this proof, $y$ denotes this pasted assignment, not the current global dual assignment. Let $M'=\bigcup_j M_{C_j}^{i_j}$. A vertex remains in its record until that record is absorbed into a successor. If two snapshot records shared a vertex, one would therefore be a successor of the other; their geometric components could not be disjoint. The selected records have disjoint snapshot endpoint sets, even though their phases may differ. Thus $M'$ is a matching.  Every edge of $M'$ lies inside one component $C_j$, where it was a matched edge at time $i_j$; hence it satisfies equality under the pasted duals.

Now check feasibility for an arbitrary edge $(r,s)\notin M'$.  If both endpoints belong to the same component $C_j$, then both pasted duals are exactly the duals from phase $i_j$, and feasibility follows from Lemma~\ref{lem:pd}.  If neither endpoint belongs to a selected component, both pasted duals are zero and the edge is feasible.

The remaining case is that $r$ belongs to some component $C_j$ and $s$ does not belong to that same component.  The server $s$ may belong to another selected component or to no selected component at all; in either case its pasted dual is nonpositive, because all server duals are nonpositive. If $C_j$ has positive length, every request in its matching restriction lies in its interior. Every server whose coordinate is in that interior is matched at phase $i_j$, because no free server lies there. Its matching edge belongs to the same record: no matching edge crosses components, and a singleton at an interior point has already been absorbed. A server outside $S^{i_j}_{C_j}$ must therefore lie outside $C_j$, or on its boundary, and hence outside the open span $\spanint(r,i_j)$ by Lemma~\ref{lem:span-contained}. If $C_j$ is a singleton, its unabsorbed request has $\bar y_{i_j}(r)=\theta$; otherwise a positive-radius span would have absorbed that singleton earlier. Its open span is consequently empty. In both cases,
\[
  |r-s|\ge \frac{\bar y_{i_j}(r)-\theta}{t},
\]
equivalently $\bar y_{i_j}(r)\le t|r-s|+\theta$.  The pasted request dual is at most $\bar y_{i_j}(r)$, and the pasted server dual is at most zero.  Hence
\[
  y(r)+y(s)\le t|r-s|+\theta.
\]
This covers the case in which the request endpoint is in a selected component and the server endpoint is outside that component.  If instead the server endpoint lies in a selected component and the request endpoint lies outside it, then either the outside request has pasted dual zero, in which case feasibility is immediate because the server dual is nonpositive, or the request belongs to some other selected component.  In the latter case we apply the preceding argument to that request's component.  Thus every nonmatching edge is feasible under the pasted dual assignment.

Every vertex not covered by $M'$ has pasted dual zero, and each edge of $M'$ satisfies the matched-edge equality. Hence
\[
  w(M')=\sum_{r\in R_i}y(r)+\sum_{s\in S}y(s).
\]
Let $T_i^O\subseteq S$ be the servers used by $\OPT_i$. Because all pasted server duals are nonpositive, omitting servers outside $T_i^O$ can only increase this sum. Feasibility, including on the tight edges of $M'$, gives
\[
\begin{aligned}
  w(M')&\le\sum_{r\in R_i}y(r)+\sum_{s\in T_i^O}y(s)\\
  &=\sum_{(r,s)\in\OPT_i}\bigl(y(r)+y(s)\bigr)\\
  &\le t\,w(\OPT_i)+i\theta.
\end{aligned}
\]
The last line sums one feasible-edge inequality over each of the $i$ optimal edges. Since the restrictions forming $M'$ are disjoint, $w(M')=\sum_j w(M_{C_j}^{i_j})$, proving~\eqref{eq:disjoint-components}.
\end{proof}

We next establish a deliberately coarse polynomial bound on the geometric length of every cumulative component.

\begin{lemma}\label{lem:dual-bound}
At the end of the search portion of every phase, every request in the alternating tree has dual value at most $2(t \cdot w(\OPT_i)+i\theta)$.  Consequently,
\[
  \bar y_i(r)\le2(t \cdot w(\OPT_i)+i\theta)
\]
for every request and phase.
\end{lemma}

\begin{proof}
We first bound the value of the path selected in phase $i$.  Compare $\OPT_i$ with the current matching $M_{i-1}$.  In the symmetric difference $M_{i-1}\oplus \OPT_i$, the new request $r_i$ is unmatched by $M_{i-1}$ and matched by $\OPT_i$; hence the component containing $r_i$ is an augmenting path $Q$ from $r_i$ to a server free
in $M_{i-1}$.  The edges of $Q\setminus M_{i-1}$ are edges of $\OPT_i$, while the edges of $Q\cap M_{i-1}$ have nonnegative cost and appear with a negative sign in $\phi$.  Also $q_{M_{i-1}}(Q)\le i$.  Therefore
\[
  \phi_{M_{i-1}}(Q)
  \le t \cdot w(\OPT_i)+i\theta.
\]
Since $P_i$ is a minimum-$\phi$ augmenting path, $\phi_{M_{i-1}}(P_i)\le t \cdot w(\OPT_i)+i\theta$.  By Lemma~\ref{lem:pd}, this is the dual value of the root $r_i$ at the end of the search step.

Now take any other request $r$ in the alternating search tree of phase $i$. There is a unique tree path from $r_i$ to $r$.  Let $U$ be the set of unmatched edges on this tree path, and let $V$ be the set of matched edges.  Every edge on the tree is tight at the end of the search.  Summing the tight equalities along the path causes all internal server and request duals to cancel, leaving
\[
  y(r_i)-y(r)=t\,w(U)-w(V)+\theta |U|.
\]
The nonnegative terms $t w(U)$ and $\theta |U|$ can be discarded from the right side after rearranging, giving
\[
  y(r)
  \le y(r_i)+w(V).
\]
The matched edges $V$ are a subset of the current matching $M_{i-1}$, so $w(V)\le w(M_{i-1})$.  By Lemma~\ref{lem:cost}, $w(M_{i-1})\le t \cdot w(\OPT_{i-1})+(i-1)\theta \le t \cdot w(\OPT_i)+i\theta$.  Combining this with the root bound gives
\[
  y(r)\le 2(t \cdot w(\OPT_i)+i\theta).
\]
Every value that can contribute to $\bar y_i(r)$ is obtained as such a search
value in some phase, so the same bound holds for all maxima $\bar y_i(r)$.
\end{proof}

\begin{corollary}\label{cor:csr-length}
Every cumulative component has length at most $4(t \cdot w(\OPT_i)+i\theta)i^2$.
\end{corollary}

\begin{proof}
By Lemma~\ref{lem:dual-bound}, every closed span has radius at most $2(t \cdot w(\OPT_i)+i\theta)/t$, and hence length at most $4(t \cdot w(\OPT_i)+i\theta)/t\le4(t \cdot w(\OPT_i)+i\theta)$. Every search interval is a connected union of spans created by requests in one search tree, and every cumulative component is a connected union of search intervals.  Over the first $i$ phases there are at most $i$ requests in each search tree, so at most $i^2$ request-tree incidences.  Thus any cumulative component is contained in the union of at most $i^2$ such spans.  The length of a connected union of intervals is at most the sum of the lengths of all intervals in the union, giving
\[
  |C|\le 4(t \cdot w(\OPT_i)+i\theta)i^2
\]
for every cumulative component $C$.
\end{proof}

\begin{lemma}\label{lem:line-search-summary}
After every phase $i$, let $\sigma_i$ denotes the set of interior-disjoint components of the cumulative search region $\csr_i$. Then:
\begin{enumerate}
  \item no free server lies in the cumulative search region at that phase;
  \item every edge of $M_i$ and every interval of $A_i$ are contained in the closure of one component of $\sigma_i$ (see the singleton records for zero-length anchor intervals above);
  \item if an arrived request $r$ lies in a component of $\sigma_i$, its $\spanint(r,i)$ is contained in that component;
  \item for every pairwise disjoint collection of components, the total sum of lengths of anchor intervals inside these components is at most $3(t \cdot w(\OPT_i)+ i\theta)i$.
\end{enumerate}
\end{lemma}

\begin{proof}
Parts~(1), (2) and~(3) of Lemma~\ref{lem:line-search-summary} are Lemma~\ref{lem:cumulative}(ii), Lemma~\ref{lem:cumulative}(i) and Lemma~\ref{lem:span-contained}, respectively.

For part~(4), fix the final prefix $i$ and put $Z=t\,w(\OPT_i)+i\theta$. For every $j\le i$, the proof of Lemma~\ref{lem:dual-bound} gives $\phi_j\le t\,w(\OPT_j)+j\theta\le Z$, and Lemma~\ref{lem:cost} gives $w(M_{j-1})\le Z$. Set $U=P_j\setminus M_{j-1}$ and $V=P_j\cap M_{j-1}$. From $\phi_j=t\,w(U)-w(V)+\theta q_j$,
\[
\begin{aligned}
  |r_j-s_j|&\le c(P_j)=w(U)+w(V)\\
  &\le \phi_j/t+(1+1/t)\,w(V)\\
  &\le(1+2/t)Z\le 3Z.
\end{aligned}
\]
The first inequality is the triangle inequality, and the second discards the nonnegative penalty $\theta q_j/t$. There are at most $i$ anchors in the prefix. Anchors assigned to pairwise disjoint records are distinct, so their total length is at most the total length of all anchors, which is bounded by $3Zi$.
\end{proof}

\subsubsection{Level Decomposition}\label{app:level-proofs}

The rest of the proof is a controlled version of the level argument from  line analysis in~\cite{Raghvendra18}.  The point of the construction is the following.  A short anchor interval can be charged locally once we look at the component in which it is born.  Components, however, keep merging over time, so we follow a component only while its length remains in the same geometric scale.  When it leaves the scale, it becomes maximal for that scale and is charged once.  This prevents the same edge from being charged at many scales, while the laminarity of cumulative search regions keeps different maximal components disjoint.

Choose
\begin{equation}\label{eq:delta}
  \delta\defeq\frac{t-1}{40t^2}.
\end{equation}
For $t>1$, this satisfies $0<\delta<1/8$. Fix a final prefix $i\ge1$ and put $Z=t\,w(\OPT_i)+i\theta>0$. We use this same value of $Z$, and the same base scale $Z/i$, for all components from phases $j\le i$. This is a retrospective choice for the analysis; it does not change the online algorithm. A component has level zero if $|C|<(1+\delta)Z/i$, including singleton records.  For $k\ge1$, it has level $k$ if
\begin{equation}\label{eq:level-definition}
  (1+\delta)^k\frac{Z}{i}
  \le |C|
  <(1+\delta)^{k+1}\frac{Z}{i}.
\end{equation}
The level of the anchor $[r_j,s_j]$, for $j\le i$, is the level of its birth record in phase $j$. Once assigned, this anchor level is unchanged even if the containing component later grows to a higher level.

\begin{corollary}\label{cor:levels}
If geometric levels use ratio $1+\delta$, beginning at scale $Z/i$, then the maximum positive level is at most
\begin{equation}\label{eq:K}
  K\le
  \left\lceil
  \log_{1+\delta}\bigl(4i^3\bigr)
  \right\rceil
  =O\!\left(\delta^{-1}\log (2i)\right)
\end{equation}
for $\eps\in(0,1]$.
\end{corollary}

\begin{proof}
A component $C$ of positive level $k$ satisfies $(1+\delta)^kZ/i\le|C|$. Corollary~\ref{cor:csr-length}, applied to the fixed prefix $i$, gives $|C|\le 4Zi^2$. Since $Z>0$, division by $Z/i$ yields
\[
  (1+\delta)^k\le\frac{|C|}{Z/i}\le 4i^3.
\]
Taking logarithms proves $k\le\log_{1+\delta}(4i^3)$, and the ceiling in~\eqref{eq:K} bounds every integer level. If no positive-level component exists, take $K=0$. Finally, $\log(1+\delta)\ge\delta/2$ for $0<\delta\le1$, while $\log(4i^3)=O(\log(2i))$. Hence $K=O(\delta^{-1}\log(2i))$, including $i=1$.
\end{proof}

When a nonempty search interval is added in phase $h$, the resulting component is recorded as newly born in that phase. Its predecessors are the old open components intersected by the search interval and the singleton records whose points enter it. These records die when they are absorbed, even if the successor has the same geometric extent as one of them. An empty search creates only a singleton record.

Let $d(C)$ be the last phase after which record $C$ is still present, or $i$ if it survives to the final prefix. Thus, if $C$ is absorbed in phase $h$, then $d(C)=h-1$. Its terminal matching is the snapshot $M_C^{d(C)}$ after that phase, before the search and augmentation of its successor phase. Its terminal endpoint sets are $S_C^{d(C)}$ and $R_C^{d(C)}$. This convention excludes vertices arriving in the phase that absorbs $C$.

\begin{lemma}\label{lem:one-predecessor}
A level-$k$ component with $k\ge1$ has at most one level-$k$
predecessor.
\end{lemma}

\begin{proof}
Let $C$ be a newly born level-$k$ component.  By definition, all its predecessors are pairwise disjoint old components whose union, together with the new search interval, forms $C$.  A level-$k$ component has length at least $(1+\delta)^k Z/i$.  If two predecessors of $C$ both had level $k$, then the length of $C$ would be at least the sum of their two lengths:
\[
  |C|\ge 2(1+\delta)^k\frac{Z}{i}.
\]
Since $\delta<1$, we have $2>1+\delta$, and hence the right-hand side is larger than $(1+\delta)^{k+1}Z/i$.  But a level-$k$ component has length strictly less than this upper threshold.  This contradiction proves that there is at most one same-level predecessor.
\end{proof}

A level-$k$ component is \emph{minimal} if none of its predecessors has level $k$.  It is \emph{maximal} if it survives to the end of processing all $i$ requests or its successor has level greater than $k$.  Starting from a maximal level-$k$ component $I$ and repeatedly following its unique same-level predecessor yields a nested chain
\[
  \mathcal E_I=(C_1\subseteq C_2\subseteq\cdots\subseteq C_p=I),
\]
where $C_1$ is minimal.  Every lower-level predecessor encountered on this recursion is placed into a set $\comp(I)$.  Standard induction on the chain gives:

\begin{lemma}\label{lem:chain}
For every maximal level-$k$ component $I$, with $k\ge1$:
\begin{enumerate}[(i)]
\item the components in $\mathcal E_I$ are nested and all have level $k$;
\item the components in $\comp(I)$ are pairwise disjoint and contained in $I$;
\item if $S_I^k$ and $R_I^k$ are the endpoints of all level-$k$ anchor intervals represented by the chain, then its terminal endpoint sets satisfy
\[
  \bigcup_{D\in\comp(I)}S_D^{d(D)}=S_I^{d(I)}\setminus S_I^k,
  \qquad
  \bigcup_{D\in\comp(I)}R_D^{d(D)}=R_I^{d(I)}\setminus R_I^k.
\]
Here the left-hand sides collect vertices inherited from lower-level predecessors. The remaining vertices are precisely the endpoints of the level-$k$ anchors of the chain. The unions are ordinary set unions; their terms are disjoint by (ii) and the record-membership convention.
\end{enumerate}
For a fixed level $k$, maximal components are pairwise disjoint and partition the level-$k$ anchor intervals.
\end{lemma}

\begin{proof}
We prove (i) and (ii) from the predecessor structure, then track the endpoint sets for (iii). Starting from a maximal level-$k$ component $I$, follow its level-$k$ predecessor backwards whenever one exists. Lemma~\ref{lem:one-predecessor} makes this predecessor unique. Stopping when none exists gives the chain $C_1,\ldots,C_p=I$. Each predecessor is contained in its successor, so all these records are nested and have level $k$, proving (i).

At a birth phase, the predecessor records are disjoint. Every predecessor not on the chain has lower level and is put into $\comp(I)$. Once such a record is absorbed, all its vertices belong to the growing chain; it cannot be recorded again as a lower-level predecessor. A later lower-level predecessor is disjoint from the chain immediately before its absorption, and therefore from all pieces already absorbed into that chain. Thus the members of $\comp(I)$ are pairwise disjoint and contained in $I$, proving (ii).

For (iii), let $h_a$ be the birth phase of $C_a$, and let $\mathcal P_a$ be its lower-level predecessors. These are precisely the members of $\comp(I)$ collected at this step. Define $S_a=S_{C_a}^{d(C_a)}$ and $R_a=R_{C_a}^{d(C_a)}$, with $S_0=R_0=\emptyset$. A record keeps the same endpoint identities while it survives. By the last paragraph of the proof of Lemma~\ref{lem:cumulative}, birth of $C_a$ preserves all predecessor endpoints and adds exactly $r_{h_a}$ and $s_{h_a}$. Consequently,
\[
\begin{aligned}
  S_a&=S_{a-1}\cup\bigcup_{D\in\mathcal P_a}S_D^{d(D)}\cup\{s_{h_a}\},\\
  R_a&=R_{a-1}\cup\bigcup_{D\in\mathcal P_a}R_D^{d(D)}\cup\{r_{h_a}\}.
\end{aligned}
\]
For $a=1$, there is no same-level predecessor and the empty sets supply this convention. These unions have disjoint terms: predecessor records own disjoint vertices, $r_{h_a}$ is a new arrival, and $s_{h_a}$ was free. Singleton predecessors contribute their matched pair in exactly the same way.

Iterating these identities to $a=p$ collects all lower-level predecessor endpoints and all new endpoints from births on the chain. The latter sets are $S_I^k$ and $R_I^k$, since an anchor has the level of its birth record. Removing them from $S_p=S_I^{d(I)}$ and $R_p=R_I^{d(I)}$ proves the two identities in (iii).

Finally, suppose two maximal level-$k$ records intersect. Laminarity makes the earlier one an ancestor of the later one. Component lengths do not decrease, so every intervening successor also has level $k$. The earlier record would then have a same-level successor, contradicting maximality. Thus maximal level-$k$ components are disjoint. Each level-$k$ anchor belongs to exactly one chain and reaches a unique maximal component, proving the asserted partition.
\end{proof}

The next lemma is the bridge between the evolving online process and a static local optimum.
For a maximal level-$k$ component $I$, let $\OPT(I)$ be the cost of an
optimal matching between $S_I^k$ and $R_I^k$.

\begin{lemma}\label{lem:local-opt}
For every positive level $k$, if $\mathcal I_k$ is the family of maximal level-$k$ components, then
\begin{equation}\label{eq:local-opt}
  \sum_{I\in\mathcal I_k}\OPT(I)
  \le2(t \cdot w(\OPT_i)+i\theta).
\end{equation}
\end{lemma}

\begin{proof}
Fix $I\in\mathcal I_k$ and let $M_I=M_I^{d(I)}$ be its terminal matching snapshot. This matches $R_I^{d(I)}$ to $S_I^{d(I)}$. For the lower-level predecessor records, put
\[
  M_{\comp(I)}=\bigcup_{D\in\comp(I)}M_D^{d(D)}.
\]
The snapshot for $D$ is taken after phase $d(D)$, before its absorption. Lemma~\ref{lem:chain}(ii) and the record-membership convention make these endpoint sets disjoint, so their union is a matching. By Lemma~\ref{lem:chain}(iii), it covers exactly $S_I^{d(I)}\setminus S_I^k$ and $R_I^{d(I)}\setminus R_I^k$, including the identities of absorbed singleton pairs.

In $M_I\oplus M_{\comp(I)}$, the degree-one vertices are therefore precisely $S_I^k\cup R_I^k$. Each is covered by $M_I$ and not by $M_{\comp(I)}$. All other nonisolated vertices have degree two, so every component is an alternating path or cycle. A path with degree-one endpoints starts and ends with an edge of $M_I$, and hence has an odd number of edges. Bipartiteness then places one endpoint in $S_I^k$ and the other in $R_I^k$.

Replace each such path by the direct edge between its endpoints and ignore the cycles. Since the paths are vertex-disjoint, the resulting edges form a matching of all vertices in $S_I^k$ and $R_I^k$. The triangle inequality bounds each new edge by the total cost of its path. Thus
\[
  \OPT(I)\le w(M_I)+w(M_{\comp(I)}).
\]
The maximal components in $\mathcal I_k$ are disjoint, and all their terminal phases are at most $i$. Lemma~\ref{lem:disjoint-components} therefore bounds $\sum_{I\in\mathcal I_k}w(M_I)$ by $t\,w(\OPT_i)+i\theta$. The lower-level records in all sets $\comp(I)$ are also pairwise disjoint: they are disjoint within one maximal component by Lemma~\ref{lem:chain}(ii), and different maximal components are disjoint. A second application of Lemma~\ref{lem:disjoint-components} bounds their total snapshot cost by the same quantity. Adding these two bounds proves~\eqref{eq:local-opt}.
\end{proof}

\subsubsection{Well-Separated Instances inside a Level}\label{app:well-seperated-geometry}

For any fixed $k$, the first component in a level-$k$ laminar structure creates a central interval with no free server inside it.  All later level-$k$ servers in the chain were still free at that birth time, so they can only lie near the two sides of the central interval.  This is exactly the well-separated configuration used in~\cite{Raghvendra18}. The next Lemma~\ref{lem:well-separated} has been proved in~\cite{Raghvendra18}.  The only new point is the last sentence of Lemma~\ref{lem:level-geometry}: because our separation parameter is proportional to $t-1$, a far edge cannot be short in the shifted net-cost sense.

\begin{definition}[$\delta$-well-separated and well-aligned]
For $\Delta>0$, define
\[
  I_L=[-\delta\Delta,0],\quad
  I_R=[\Delta,(1+\delta)\Delta],\quad
  I_A=[-\delta\Delta,(1+\delta)\Delta].
\]
An instance $(S',R')$ over the server set $S'$ and request set $R'$ such that $|S'| = |R'|$ is $\delta$-well-separated if,
$S'\subseteq I_L\cup I_R$ and $R'\subseteq I_A$.
Let
\[
  I_L^+=[-\delta\Delta,\delta\Delta],\qquad
  I_R^+=[(1-\delta)\Delta,(1+\delta)\Delta].
\]
Given a perfect matching $\mathcal M$ between $S'$ and $R'$, a matching edge is \emph{close} if both endpoints lie in the same one of $I_L^+,I_R^+$; it is \emph{far} if its endpoints lie in opposite ones; all remaining edges are \emph{medium}. $\mathcal M^{\cl}, \mathcal M^{\med}, \mathcal M^{\far} \subseteq \mathcal M$ denote the sets of close, medium and far matching edges of $\mathcal M$ respectively.  The matching is $\delta$-well-aligned if close edges in $I_L^+$ have the server to the left of the request, and close edges in $I_R^+$ have the server to the right of the request.
\end{definition}

\begin{lemma}[\cite{Raghvendra18}]\label{lem:well-separated}
Let $0<\delta\le1/8$.  If $\mathcal M$ is a $\delta$-well-aligned matching of a $\delta$-well-separated instance and $O$ is the optimal matching of the same endpoints, then
\begin{equation}\label{eq:well-separated}
  w(\mathcal M^{\cl})+w(\mathcal M^{\med})
  \le
  \left(\frac{2}{\delta}+3\right)w(O)
  +\frac{4\delta}{1-2\delta}\,w(\mathcal M^{\far}).
\end{equation}
\end{lemma}

The level decomposition creates exactly such instances.

\begin{lemma}
\label{lem:level-geometry}
Let $I$ be a maximal component of level $k\ge1$, and let $M_I^k$ be its level-$k$ anchor intervals between $S_I^k$ and $R_I^k$. Then $(S_I^k,R_I^k)$ is a $\delta$-well-separated instance and $M_I^k$ is $\delta$-well-aligned.  Further, every far edge of $M_I^k$ is a long anchor interval.
\end{lemma}

\begin{proof}
Let $C_1$ be the first, minimal, component in the chain $\mathcal E_I$, and set $\Delta=|C_1|$.  Translate only for notation so that $C_1=(0,\Delta)$; no metric statement changes under translation.  Every later component in the chain contains $C_1$ and has the same level as $C_1$.  Since all same-level components have lengths within a factor $1+\delta$, any chain component $C$ has length less than $(1+\delta)\Delta$.  Because it contains the whole interval $(0,\Delta)$, it cannot extend more than $\delta\Delta$ to the left of $0$ or more than $\delta\Delta$ to the right of $\Delta$.  Thus
\[
  C\subseteq[-\delta\Delta,(1+\delta)\Delta].
\]

Let $b$ be the birth phase of $C_1$.  The level-$k$ servers $S_I^k$ are selected by anchor edges born during the chain, hence none of them has been selected before phase $b$.  They are therefore free at the start of phase $b$.  By Lemmas~\ref{lem:cumulative} and~\ref{lem:selected-boundary}, the server selected in phase $b$ lies on $\bd(C_1)$, and every other server free at its start lies outside $C_1$ after the phase. Boundary points are allowed: the search interval is open, while server locations in the side intervals are included. Since all these servers also lie in the window just displayed, they must lie in the two side intervals
\[
  [-\delta\Delta,0]\cup[\Delta,(1+\delta)\Delta].
\]
The requests $R_I^k$ lie in chain components and hence in the full window $[-\delta\Delta,(1+\delta)\Delta]$.  This is exactly the definition of a $\delta$-well-separated instance.

Next we verify well-alignment.  Consider a close anchor edge $(r_j,s_j)$ in the right cluster $[(1-\delta)\Delta,(1+\delta)\Delta]$.  We need to show that its server is to the right of its request.  Suppose the opposite: $s_j<r_j$.  Since servers in the right side interval are at least $\Delta$, we have $\Delta\le s_j<r_j\le(1+\delta)\Delta$.  Let $C_j$ be the level-$k$ component born when this anchor edge is created.  The component $C_j$ belongs to the chain, so it contains $C_1=(0,\Delta)$; it also contains the request $r_j$.  Being an interval, it contains the whole segment from points just left of $\Delta$ to $r_j$.  Therefore $s_j$ is an interior point of $C_j$ (or, if $s_j=\Delta$, it is approached from both sides in the union that creates $C_j$).  This contradicts Lemma~\ref{lem:selected-boundary}, which says that the selected server of an anchor edge is a boundary point of its birth component.  Thus every close edge in the right cluster is right-oriented.  The argument for the left cluster is
symmetric, so $M_I^k$ is well-aligned.

It remains to prove that a far edge cannot be short.  A far edge has endpoints in opposite enlarged side intervals, and therefore its direct cost is at least $(1-2\delta)\Delta$.  If the corresponding phase is $j$, then $P_j$ is an augmenting path from $r_j$ to $s_j$.  By the triangle inequality,
\[
  c(P_j)\ge |r_j-s_j|\ge(1-2\delta)\Delta.
\]
If $P_j$ were short, then by definition of shortness, $c(P_j)\le4\psi_j/(t-1)$, equivalently
\[
  \psi_j\ge \frac{t-1}{4}c(P_j)
  \ge \frac{t-1}{4}(1-2\delta)\Delta.
\]
At the end of the search in phase $j$, the root dual is $y(r_j)=\phi(P_j)=\psi_j+\theta$.  Hence the shifted span radius of $r_j$ is
\[
  \frac{y(r_j)-\theta}{t}=\frac{\psi_j}{t}
  \ge \frac{(t-1)(1-2\delta)}{4t}\Delta.
\]
With $\delta=(t-1)/(40t^2)$ and $t\ge1$, the last quantity is at least $3\delta\Delta$.  Thus the span of $r_j$ extends at least $3\delta\Delta$ from $r_j$.
Since the edge is far, either $r_j\in I_L^+=[-\delta\Delta,\delta\Delta]$ or $r_j\in I_R^+=[(1-\delta)\Delta,(1+\delta)\Delta]$. In the first case,
\[
r_j-3\delta\Delta\leq -2\delta\Delta<-\delta\Delta,
\]
while in the second case,
\[
r_j+3\delta\Delta\geq (1+2\delta)\Delta>(1+\delta)\Delta.
\]
Hence the span of $r_j$ is not contained in $[-\delta\Delta,(1+\delta)\Delta]$. But the span of the root request is contained in its search interval and hence in the birth component of the level-$k$ edge.  That birth component is a member of the chain and should be contained in $I$, a contradiction. Therefore every far edge is long.
\end{proof}

\subsubsection{Bounding the Short Anchor Intervals}\label{app:short-anchor-full}

We now put the pieces together.  Recall  each anchor edge has exactly one level.  For a fixed level $k$, the maximal level-$k$ components partition the level-$k$ anchor edges.  Inside each such component, Lemma~\ref{lem:level-geometry} gives a static well-separated line
instance.  In that static instance, a short edge cannot be far, so every short edge is either close or medium.  The far edges are long and will be absorbed using Lemma~\ref{lem:short-edge-reduction}.

\begin{lemma}\label{lem:short-anchor-bound}
\[
  w(A_H) \leq O\!\left(\eps^{-2}\log (2i)\right)(t \cdot w(\OPT_i) + i\theta).
\]
\end{lemma}

\begin{proof}
Let $K$ be the maximum positive level from Corollary~\ref{cor:levels}.  A short level-zero edge has cost less than $(1+\delta)Z/i$, so their total cost is at most $(1+\delta)Z$; zero-length anchors contribute nothing. For a level $k \ge 1$ and a maximal component $I\in\mathcal I_k$, Lemma~\ref{lem:level-geometry} says that every short edge of $M_I^k$ is close or medium.  Applying Lemma~\ref{lem:well-separated} and then Lemma~\ref{lem:local-opt} gives
\begin{align}
  w(A_H)
  &\le (1+\delta)Z+
  \sum_{k=1}^K\sum_{I\in\mathcal I_k}
  \bigl(w((M_I^k)^{\cl})+w((M_I^k)^{\med})\bigr)\nonumber\\
  &\le
  (1+\delta)Z+
  \left(\frac{2}{\delta}+3\right)
  \sum_{k=1}^K\sum_{I\in\mathcal I_k}\OPT(I)
  +\frac{4\delta}{1-2\delta}
  \sum_{k=1}^K\sum_{I\in\mathcal I_k}w((M_I^k)^{\far})\nonumber\\
  &\le
  \left[1+\delta+2\left(\frac{2}{\delta}+3\right)K\right]Z
  +\gamma\,w(A_L),
  \label{eq:short-preabsorb}
\end{align}
where
\[
  \gamma\defeq\frac{4\delta}{1-2\delta}.
\]
In the last step, the far-edge sum is at most $w(A_L)$ because every anchor edge is assigned to one level and one maximal component, and every far edge is long. By Lemma~\ref{lem:short-edge-reduction},
$w(A_L)\le\rho\, w(A_H)$ with
\[
  \rho=\frac{3t+1}{t-1}.
\]
Our choice of $\delta = (t-1)/(40t^2)$ leads to:
\begin{equation}\label{eq:absorb}
  \gamma\rho
  =\frac{4(3t+1)}{40t^2-2(t-1)}
  \le\frac12
  \qquad(t\ge1).
\end{equation}
Indeed, the final inequality is equivalent to $20t^2-13t-3\ge0$, which holds for $t\ge1$. Combining \eqref{eq:short-preabsorb} and \eqref{eq:absorb} yields
\begin{equation}\label{eq:short-final}
  w(A_H)
  \le
  2\left[1+\delta+2
  \left(\frac{2}{\delta}+3\right)K\right]Z.
\end{equation}

For $\eps\in(0,1]$ and $t=1+(\eps/16)$ we have,
\[
  \delta=\frac{\eps}{640(1+\frac{\eps}{16})^2}
  \ge\frac{\eps}{1440}.
\]
Together with \eqref{eq:K}, equation \eqref{eq:short-final} gives the bound of the lemma.
\end{proof}

\subsubsection{Completing the Recourse Bound}

We can now close the loop promised at the beginning of the section.
By Lemmas~\ref{lem:short-edge-reduction} and~\ref{lem:short-anchor-bound},
\[
  \Psi\le 2t\,w(A_H) \le O\!\left(\eps^{-2}\log (2i)\right)(t \cdot w(\OPT_i) + i\theta).
\]
Corollary~\ref{cor:global-accounting} then gives
\[
  \theta\sum_{j=1}^i\rec_j\le\Psi .
\]
Together, these yield
\[
  \theta\sum_{j=1}^i\rec_j \le O\!\left(\eps^{-2}\log (2i)\right)(t \cdot w(\OPT_i) + i\theta)
\]
This completes the proof of Theorem~\ref{thm:fixed-theta}. By~\eqref{eq:recourse-definition}, the paths $P_1,\ldots,P_i$ have $\sum_{j=1}^i(2q_j-1)=i+2\sum_{j=1}^i\rec_j$ edges in total, so this bound also bounds the total number of edges of the augmenting paths. 

\section{Removing the Assumption on \texorpdfstring{$\theta$}{theta}}
\label{sec:remove-theta}

In this section, we show how to use the blackbox \rrm{} algorithm from Section~\ref{sec:rrm} 
to design an online algorithm with the desired bounds of Theorem~\ref{thm:main}.  Our main algorithm works in phases which we call \emph{epochs}. Roughly speaking, inside each epoch, we would use $\theta = O(\eps.W/n')$, where $W$ is a constant-factor estimate for the offline optimum for any prefix of requests inside the epoch and $n'$ is a constant factor estimate of the number of requests arriving inside each epoch. It is not hard to see that plugging this value of $\theta$ into Theorem~\ref{thm:fixed-theta} yields Theorem~\ref{thm:main} for one epoch. However, there are several hurdles - firstly, we need to decide what happens to the previous epochs once a new epoch starts. This is especially important since if the same request is involved in all the epochs, then the recourse blows up by a factor $\log \Delta$, where $\Delta$ is the spread of the metric. Hence, we should ideally freeze some of the past assignments. But this can potentially cause the cost of future matchings to rise unboundedly since some of the servers are blocked by frozen requests. We show by a delicate argument based on symmetric differences between matchings and the metric nature of the problem that this can be handled with only an additional loss of $(1+\eps)$ in the competitive ratio. We spell out all the details now. Throughout this section, we fix
$\eta:=\frac{\varepsilon}{8}, t:=1+\frac{\eta}{2}$.
After every arrival, the algorithm computes the value  of the prefix optimum (this is possible in polynomial time using  Hungarian algorithm~\cite{Kuhn55})
$w(\OPT_i)$. For ease of exposition,
we assume in this section that $w(\OPT_1)>0$; the harmless zero-optimal initialization and all endpoint conventions are given in
Section~\ref{app:dynamic-scale-details}.

\subsection{Epochs, Blocks, and Active Windows}
\label{subsec:main-epochs-windows}

Set $\tau_{-1}:=0$ and $\tau_0:=1$.  When epoch $k$ opens at time $\tau_k$, its
optimal-scale estimate is
\begin{equation}
        W_k:=w(\OPT_{\tau_k}).
        \label{eq:main-Wk}
\end{equation}
The epoch remains current until the first later prefix whose optimum is at
least $W_k/\eta$.  More precisely, if such an index exists, define
\begin{equation}
        \tau_{k+1}
        :=\min\left\{i>\tau_k:
                 w(\OPT_i)\ge \frac{W_k}{\eta}\right\}.
        \label{eq:main-next-epoch}
\end{equation}
The request $r_{\tau_{k+1}}$ is processed directly by epoch $k+1$, rather than
first being processed with the old parameter.  Thus, whenever request $r_i$ is processed during epoch-$k$,
\begin{equation}
        W_k\le w(\OPT_i)<\frac{W_k}{\eta},
        \qquad
        W_{k+1}\ge\frac{W_k}{\eta}.
        \label{eq:main-epoch-range}
\end{equation}
 Since $w(\OPT_i)$ is nondecreasing in $i$, the estimate $W_k$ approximates the current optimum within the factor $1/\eta$ throughout epoch $k$, and consecutive scales differ by at least this factor.

It is useful to group the requests between consecutive epoch openings.  Set
$\mathcal B_{-1}:=\{r_1\}$ and, for every completed epoch $k\ge0$, let
\begin{equation}
        \mathcal B_k
        :=\{r_{\tau_k+1},r_{\tau_k+2},\ldots,r_{\tau_{k+1}}\}.
        \label{eq:main-blocks}
\end{equation}
The final block is defined analogously, ending at $r_n$.  The right endpoint
$r_{\tau_{k+1}}$ is placed in $\mathcal B_k$ only for accounting; as stated
above, it is processed after epoch $k+1$ opens.

At the opening of epoch $k$,  the algorithm stores a checkpoint
\begin{equation}
        \overline M_k:=M_{\tau_k},
        \label{eq:main-checkpoint}
\end{equation}
During epoch $k$, the matching frozen from all future changes is
\begin{equation}
        F_k:=\overline M_{k-1},
        \label{eq:main-frozen}
\end{equation}
where $\overline M_{-1}$ is empty under the standing initialization.  Thus the checkpoint created at the opening of one epoch becomes frozen only when the
next epoch opens.  This is the one-epoch lag. This delay keeps the frozen matching cheap: $\overline M_{k-1}$ costs about $W_{k-1}\le\eta W_k$, whereas $\overline M_k$ costs about $W_k$ (Lemma~\ref{lem:dynamic-competitive}).

For a time $i$ processed under epoch $k$, the active requests are precisely
\begin{equation}
        U_k(i)
        :=\{r_{\tau_{k-1}+1},r_{\tau_{k-1}+2},\ldots,r_i\},
        \qquad
        m_k(i):=|U_k(i)|.
        \label{eq:main-active-prefix}
\end{equation}
Equivalently, the active set consists of the previous block and the portion of
the current block seen so far. These are exactly the requests not matched by $F_k$.  The final accounting window associated with
epoch $k$ is
\begin{equation}
        U_k:=\mathcal B_{k-1}\cup\mathcal B_k,
        \qquad
        N_k:=|U_k|.
        \label{eq:main-final-window}
\end{equation}
 It contains every request that is active at some time of epoch $k$.
Every block occurs in at most two such windows.  Consequently,
\begin{equation}
        \sum_k N_k\le 2n.
        \label{eq:main-window-overlap}
\end{equation}
This elementary overlap bound is the reason that a recourse estimate
proportional to $N_k$ can be summed without paying for the number of epochs. Figure~\ref{fig:epochs} illustrates these definitions.
\begin{figure}[t]
\centering
\begin{tikzpicture}[x=0.95cm,y=0.5cm]
  \foreach \i in {1,...,12}{
    \fill (\i,0) circle (2pt);
    \node[below=1pt,font=\scriptsize] at (\i,0) {$r_{\i}$};
  }
  \foreach \a/\b/\l in {1/4/{epoch $0$},5/8/{epoch $1$},9/12/{epoch $2$}}{
    \draw (\a-0.3,0.9) -- (\a-0.3,1.2) -- (\b+0.3,1.2) -- (\b+0.3,0.9);
    \node[above,font=\scriptsize] at ({(\a+\b)/2},1.2) {\l};
  }
  \foreach \a/\b/\l in {1/1/{$\mathcal B_{-1}$},2/5/{$\mathcal B_0$},6/9/{$\mathcal B_1$},10/12/{$\mathcal B_2$}}{
    \draw (\a-0.3,-1.6) -- (\a-0.3,-1.9) -- (\b+0.3,-1.9) -- (\b+0.3,-1.6);
    \node[below,font=\scriptsize] at ({(\a+\b)/2},-1.9) {\l};
  }
\end{tikzpicture}

{\small (a)}

\medskip
\begin{tikzpicture}[x=2.6cm,y=0.68cm]
  \tikzset{cell/.style={draw,minimum width=2.6cm,minimum height=0.68cm,font=\scriptsize,inner sep=0pt}}
  \foreach \c/\l in {0/{epoch $0$},1/{epoch $1$},2/{epoch $2$}}
     \node[font=\scriptsize] at (\c+0.5,0.55) {\l};
  \foreach \r/\l in {0/{$\mathcal B_{-1}$},1/{$\mathcal B_0$},2/{$\mathcal B_1$},3/{$\mathcal B_2$}}
     \node[font=\scriptsize,anchor=east] at (-0.06,-\r-0.5) {\l};
  \foreach \c/\r/\f/\t in {
     0/0/black!8/{arriving},  1/0/black!45/{frozen},    2/0/black!45/{frozen},
     0/1/black!8/{arriving},  1/1/black!8/{active},     2/1/black!45/{frozen},
     0/2/white/{},            1/2/black!8/{arriving},   2/2/black!8/{active},
     0/3/white/{},            1/3/white/{},             2/3/black!8/{arriving}}
     \node[cell,fill=\f] at (\c+0.5,-\r-0.5) {\t};
  \draw[very thick] (0.04,-0.04) rectangle (0.96,-1.96);
  \draw[very thick] (1.04,-1.04) rectangle (1.96,-2.96);
  \draw[very thick] (2.04,-2.04) rectangle (2.96,-3.96);
\end{tikzpicture}

{\small (b)}
\caption{Epochs, blocks and active windows. (a)~Epochs (above) and blocks (below) for $\tau_0=1$, $\tau_1=5$,
$\tau_2=9$ and $n=12$. (b)~The state of each block in each epoch; the thick boxes are the active windows $U_0$, $U_1$
and $U_2$. In epoch $k$, the requests of $\mathcal B_k$ arrive, the requests of $\mathcal B_{k-1}$ remain active,
and all earlier requests are frozen in $F_k=\overline M_{k-1}$. The last request of $\mathcal B_k$ (here $r_5$ and
$r_9$) arrives at the opening of epoch $k+1$. Each block meets at most two active windows, which
gives~\eqref{eq:main-window-overlap}. }
\label{fig:epochs}
\end{figure}

\subsection{The Dynamic Algorithm}
\label{subsec:dynamic-algorithm}

During epoch $k$, the frozen matching $F_k$ is never modified. Let $\srv(F_k)$ denote the server set in $F_k$.  The algorithm
matches the active requests $U_k(i)$ only to the residual server set
\begin{equation}
        S_k:=S\setminus\srv(F_k),
        \label{eq:main-residual-servers}
\end{equation}
and maintains
\begin{equation}
        M_i=F_k\cup M_i^A,
        \label{eq:main-decomposition}
\end{equation}
where $M_i^A$ is the active matching. Removing the requests and the servers covered by $F_k$ leaves an instance of online matching on the line with server set $S_k$, the \emph{residual instance} of epoch $k$; within the epoch, the algorithm runs \rrm{} on this instance.

Suppose for a moment that $N_k$ were known and that \rrm{} were run on the residual instance with $\theta=\eta W_k/N_k$. By the cost part of Theorem~\ref{thm:fixed-theta}, the additive loss would be at most $N_k\theta=\eta W_k\le\eta\,w(\OPT_i)$, and by its recourse part the total recourse would be $O(\eta^{-4}N_k\log(2n))$, that is, $O(\eta^{-4}\log(2n))$ per active request (see the proof of Lemma~\ref{lem:window-recourse}).

The number $N_k$ is unknown when epoch $k$ opens.  We therefore use powers of
two as size estimates.  For $m\ge1$, define
\begin{equation}
        \kappa(m):=\left\lceil\log_2 m\right\rceil,
        \qquad
        \widehat n(m):=2^{\kappa(m)},
        \label{eq:main-size-level}
\end{equation}
with $\kappa(1)=0$. Thus $m\le\widehat n(m)<2m$, and for $m\ge2$ we have $\kappa(m)>\kappa(m-1)$ if and only if $m-1$ is a power of two.  If the active set currently has size $m=m_k(i)$, the
penalty used by the active simulation is
\begin{equation}
        \theta_{k,\kappa(m)}
        :=\eta\frac{W_k}{2^{\kappa(m)}}.
        \label{eq:main-theta}
\end{equation}
In particular,
\begin{equation}
        m\,\theta_{k,\kappa(m)}\le \eta W_k.
        \label{eq:main-additive-budget}
\end{equation}
 Thus the additive loss stays at most $\eta W_k$ for every size of the active set, and the penalty changes only when the size of the active set exceeds a power of two; each change halves it.

Theorem~\ref{thm:fixed-theta} is a statement about a single run of \rrm{} with a fixed penalty that starts from the empty matching. When the penalty is halved, the current run cannot simply be continued with the new penalty: a nonmatching edge that is tight for the old penalty violates~\eqref{eq:dual-unmatched} for the new one. Instead, the algorithm always maintains the matching that a single run with the current penalty would have computed on the current active requests.

We use the following replay operation.  Given $F_k$, an ordered active set
$U_k(i)$, and a level $j$ satisfying $m_k(i)\le2^j$, run the fixed-parameter
algorithm of Theorem~\ref{thm:fixed-theta} from an empty active matching on the requests of
$U_k(i)$ in their original arrival order, using only $S_k$ and the fixed
penalty $\theta_{k,j}=\eta W_k/2^j$.
A fixed deterministic tie-breaking rule makes the terminal state unique.  A replay is only a computation: its intermediate augmentations are not applied to the maintained matching.  The algorithm installs only the terminal active matching and terminal internal state.  Hence a replay on $m$ active requests causes at most $m$ actual reassignments. Installing the terminal dual values is an internal operation and causes no recourse.

The update rule is now as follows.

\begin{enumerate}
    \item[\textnormal{(i)}] \textbf{Opening epoch $k$.}
    Set $F_k=\overline M_{k-1}$ and
    $W_k=w(\OPT_{\tau_k})$.  At this time the active set is
    $U_k(\tau_k)=\mathcal B_{k-1}$.  Let
    $j=\kappa(m_k(\tau_k))$, replay this active set with penalty
    $\theta_{k,j}$ on $S_k$, and install the terminal matching.  Store the
    resulting complete matching as the checkpoint
    $\overline M_k=M_{\tau_k}$.  The checkpoint remains unchanged throughout
    epoch $k$.

    \item[\textnormal{(ii)}] \textbf{An ordinary arrival within epoch $k$.}
    Suppose $r_i$ arrives and~\eqref{eq:main-epoch-range} still holds for
    epoch $k$.  Put $m=m_k(i)$ and $j=\kappa(m)$.  If
    $\kappa(m-1)=j$, continue the current fixed-$\theta_{k,j}$ run by one
    ordinary augmenting-path step.  If $\kappa(m-1)<j$, the size estimate has
    doubled; replay all of $U_k(i)$ with the new penalty $\theta_{k,j}$ and
    install only its terminal state.

    \item[\textnormal{(iii)}] \textbf{A scale change.}
    If the arriving request $r_i$ satisfies
    $w(\OPT_i)\ge W_k/\eta$, set $\tau_{k+1}=i$ and open epoch $k+1$
    immediately.  Thus $F_{k+1}=\overline M_k$, the new scale is
    $W_{k+1}=w(\OPT_i)$, and the new active set is replayed according to
    part~(i).  The triggering request is processed only in this new replay. If an arrival raises the optimum to at least $W_k/\eta$ and the active size beyond a power of two at the same time, it opens epoch $k+1$, so this case applies.
\end{enumerate}

The two dynamic guesses play different roles.  Increasing $W_k$ keeps the
additive loss in Theorem~\ref{thm:fixed-theta} proportional to the current optimum.  Increasing
the size level replaces the global factor $n$ in a fixed-parameter recourse
bound by the size of the current active window.  Freezing ensures that no
request belongs to active windows at more than two consecutive scales.

\subsection{Full Details for the Dynamic-Scale Wrapper}
\label{app:dynamic-scale-details}

This section gives the precise event order, the exact active-window
convention, and the definitions used in the complete proofs of Lemmas~\ref{lem:metric-freezing},
\ref{lem:dynamic-competitive}, and~\ref{lem:window-recourse} in Section~\ref{subsec:main-dynamic-analysis}.  We invoke
Theorem~\ref{thm:fixed-theta} with accuracy parameter $8\eta$, where $\eta\in(0,\eps/8]$ and therefore use
\begin{equation}
        t=1+\frac{\eta}{2}.
        \label{eq:app-t}
\end{equation}
All minimum-net-cost augmenting paths are selected using one fixed
deterministic tie-breaking rule.  Thus every replay has a uniquely defined
terminal matching and internal state.  We write
\[
        L_n:=\log(2n).
\]
Bounding the factor $\log (2i)$ in Theorem~\ref{thm:fixed-theta} by $L_n$ only weakens its bound
and applies also when $n=1$.

\subsubsection{Recourse of a matching replacement}
\label{subsec:appendix-replacement-model}

For a matching $F$, let $\srv(F)$ denote the set of its server endpoints.  The
dynamic wrapper occasionally replaces one active matching by another instead
of executing the intermediate augmentations of a replay.  If, while
processing $r_i$, a matching $M^-$ on $R_{i-1}$ is replaced by a matching
$M^+$ on $R_i$, define the recourse of this replacement to be
\begin{equation}
        \Delta_i(M^-,M^+)
        :=\bigl|\{r_h:h<i,\ M^-(r_h)\neq M^+(r_h)\}\bigr|.
        \label{eq:app-replacement-recourse}
\end{equation}
Only requests that arrived before $r_i$ are counted.  If several matching
replacements are made while processing one arrival, their recourse values are
added.  For an ordinary augmentation along a path with $q_i$ nonmatching
edges,~\eqref{eq:app-replacement-recourse} equals $q_i-1$, and hence agrees
with the definition of $\rec_i$ in~\eqref{eq:recourse-definition}.

A replay also computes the terminal dual state of the fixed-parameter
algorithm.  Installing dual variables is an internal computational operation
and causes no recourse.  After the terminal state is installed, later ordinary
arrivals continue from exactly the state that the corresponding fixed-$\theta$
run would have reached.  Removing the requests and servers covered by a
frozen matching leaves another instance of online matching on the line.
Therefore Theorem~\ref{thm:fixed-theta} applies verbatim to every residual replay; its logarithmic
factor is at most $L_n$ because the residual instance has at most $n$ servers.

\subsubsection{Epochs, blocks, snapshots, and active windows}
\label{subsec:appendix-formal-epochs}

We first dispose of zero-cost prefixes.  Let
\[
        p:=\min\{i\in[n]:w(\OPT_i)>0\},
\]
with $p=n+1$ if the set is empty.  For $i<p$, every request can be assigned to
an unused server at the same location: because $w(\OPT_i)=0$, at every point
of the metric the number of arrived requests is at most the number of servers
at that point.  These assignments have zero cost and require no recourse.  If
$p=n+1$, this handles the entire sequence.  Henceforth assume $p\le n$ and let
$M_{p-1}$ denote the zero-cost matching of the first $p-1$ requests.

For the initialization, set
\begin{equation}
        \tau_{-1}:=p-1,
        \qquad
        \overline M_{-1}:=M_{p-1},
        \qquad
        \mathcal B_{-1}:=\{r_p\}.
        \label{eq:app-initial-state}
\end{equation}
The first epoch opens at
\begin{equation}
        \tau_0:=p,
        \qquad
        W_0:=w(\OPT_{\tau_0})>0.
        \label{eq:app-first-boundary}
\end{equation}
At time $\tau_0$, the epoch-$0$ replay defined in
Section~\ref{subsec:appendix-exact-output} is installed and the resulting
complete matching is stored as $\overline M_0$.

Suppose $\tau_k$ and
\[
        W_k:=w(\OPT_{\tau_k})
\]
have been defined.  If an index $i>\tau_k$ satisfies
\[
        w(\OPT_i)\ge\frac{W_k}{\eta},
\]
let $\tau_{k+1}$ be the least such index and set
\begin{equation}
        W_{k+1}:=w(\OPT_{\tau_{k+1}}).
        \label{eq:app-next-scale}
\end{equation}
If no such index exists, epoch $k$ is the final epoch; denote its index by
$K$.  For every $k<K$,
\begin{equation}
        W_{k+1}\ge\frac{W_k}{\eta}.
        \label{eq:app-scale-growth}
\end{equation}
Moreover, whenever the epoch-$k$ update rule is used,
\begin{equation}
        W_k\le w(\OPT_i)<\frac{W_k}{\eta}.
        \label{eq:app-scale-range}
\end{equation}
The request $r_{\tau_{k+1}}$ that detects a new scale is not processed with
the old epoch-$k$ parameter.  After it arrives, the algorithm computes
$w(\OPT_{\tau_{k+1}})$, detects the boundary, and directly installs the
epoch-$(k+1)$ replay.  This convention is necessary because one request may
increase the optimum by an arbitrarily large factor.

For $0\le k<K$, define the block
\begin{equation}
        \mathcal B_k
        :=\{r_{\tau_k+1},r_{\tau_k+2},\ldots,r_{\tau_{k+1}}\},
        \label{eq:app-block}
\end{equation}
and define the final block by
\begin{equation}
        \mathcal B_K
        :=\{r_{\tau_K+1},r_{\tau_K+2},\ldots,r_n\}.
        \label{eq:app-final-block}
\end{equation}
Thus $\mathcal B_{-1},\mathcal B_0,\ldots,\mathcal B_K$ partition
$\{r_p,r_{p+1},\ldots,r_n\}$.  The convention that the right boundary request
belongs to the preceding block is only for window accounting; that request is
processed by the new epoch, as specified above.

Immediately after the epoch-$k$ replay has been installed at time $\tau_k$,
the algorithm stores the immutable checkpoint
\begin{equation}
        \overline M_k:=M_{\tau_k}.
        \label{eq:app-checkpoint}
\end{equation}
During epoch $k$, the frozen matching and the residual server set are
\begin{equation}
        F_k:=\overline M_{k-1},
        \qquad
        S_k:=S\setminus\srv(F_k).
        \label{eq:app-frozen-and-servers}
\end{equation}
For a time $i$ at which the epoch-$k$ rule is used, define the active prefix
and its cardinality by
\begin{equation}
        U_k(i)
        :=\{r_{\tau_{k-1}+1},r_{\tau_{k-1}+2},\ldots,r_i\},
        \qquad
        m_k(i):=|U_k(i)|=i-\tau_{k-1}.
        \label{eq:app-active-prefix}
\end{equation}
The final active window associated with epoch $k$ is
\begin{equation}
        U_k:=\mathcal B_{k-1}\cup\mathcal B_k,
        \qquad
        N_k:=|U_k|.
        \label{eq:app-final-window}
\end{equation}
For $k<K$, the final request of $\mathcal B_k$ is processed by epoch $k+1$;
including it in $U_k$ only enlarges the upper bounds below.  Every block occurs
in at most two active windows.  Therefore
\begin{align}
        \sum_{k=0}^{K}N_k
        &=|\mathcal B_{-1}|
          +2\sum_{k=0}^{K-1}|\mathcal B_k|
          +|\mathcal B_K| \\
        &\le 2(n-p+1)
        \le 2n.
        \label{eq:app-window-sum}
\end{align}

The checkpoint chain is nested.

\begin{lemma}
\label{lem:app-checkpoint-nesting}
For every $k\in\{0,1,\ldots,K\}$,
\begin{equation}
        \overline M_{k-1}\subseteq\overline M_k.
        \label{eq:app-checkpoint-nesting}
\end{equation}
\end{lemma}

\begin{proof}
At time $\tau_k$, the epoch-$k$ matching is installed with frozen part
$F_k=\overline M_{k-1}$.  The active replay uses only servers in $S_k$ and
matches only requests not covered by $F_k$.  Hence $M_{\tau_k}$ is the disjoint
union of $\overline M_{k-1}$ and an active matching.  Since
$\overline M_k=M_{\tau_k}$ by~\eqref{eq:app-checkpoint}, the inclusion follows.
\end{proof}

\subsubsection{Exact two-parameter output rule}
\label{subsec:appendix-exact-output}

Fix an epoch $k$.  List its active requests in arrival order as
\begin{equation}
        u_{k,m}:=r_{\tau_{k-1}+m},
        \qquad m=1,2,\ldots,N_k.
        \label{eq:app-active-order}
\end{equation}
For every integer $j\ge0$, define
\begin{equation}
        \theta_{k,j}:=\eta\frac{W_k}{2^j}.
        \label{eq:app-theta-kj}
\end{equation}
For $1\le m\le2^j$, let $\widetilde M_{k,j}(m)$ be the terminal active
matching obtained by running the fixed-parameter algorithm of Theorem~\ref{thm:fixed-theta},
from the empty active matching, on
$u_{k,1},u_{k,2},\ldots,u_{k,m}$, using server set $S_k$ and fixed penalty
$\theta_{k,j}$.  The notation includes the corresponding terminal dual state,
although only the matching is displayed.

For an integer $m\ge1$, let
\begin{equation}
        \kappa(m):=\left\lceil\log_2m\right\rceil,
        \qquad \kappa(1):=0.
        \label{eq:app-size-level}
\end{equation}
At every output time $i$ in epoch $k$, the maintained matching is
\begin{equation}
        M_i
        :=F_k\cup
          \widetilde M_{k,\kappa(m_k(i))}\bigl(m_k(i)\bigr).
        \label{eq:app-output-rule}
\end{equation}
Equation~\eqref{eq:app-output-rule} also specifies the implementation.

\begin{figure}[t]
\centering
\resizebox{\linewidth}{!}{%
\begin{tikzpicture}[x=0.98cm,y=1cm,>={Latex[length=2mm]},
  st/.style={draw,minimum width=0.6cm,minimum height=0.5cm,inner sep=0pt,font=\scriptsize},
  cmp/.style={st,dashed,draw=black!55,text=black!55},
  mnt/.style={st,very thick,fill=black!10},
  ph/.style={->,black!45},
  ord/.style={->,very thick},
  rep/.style={->,very thick},
  lab/.style={font=\scriptsize}]
  \node[lab,anchor=east] at (-0.55,3.45) {active requests $m$};
  \foreach \b in {0,...,10} \node[lab] at (\b,3.45) {$\b$};
  \node[lab,anchor=east,align=right] at (-0.55,2.4) {penalty $\theta_{k,2}=\eta W_k/4$};
  \node[lab,anchor=east,align=right] at (-0.55,1.2) {penalty $\theta_{k,3}=\eta W_k/8$};
  \node[lab,anchor=east,align=right] at (-0.55,0)   {penalty $\theta_{k,4}=\eta W_k/16$};
  \foreach \b in {0,1,2} \node[cmp] (a\b) at (\b,2.4) {$\b$};
  \foreach \b in {3,4}   \node[mnt] (a\b) at (\b,2.4) {$\b$};
  \foreach \b/\c in {0/1,1/2,2/3} \draw[ph] (a\b) -- (a\c);
  \draw[ord] (a3) -- (a4);
  \foreach \b in {0,...,4} \node[cmp] (b\b) at (\b,1.2) {$\b$};
  \foreach \b in {5,...,8} \node[mnt] (b\b) at (\b,1.2) {$\b$};
  \foreach \b/\c in {0/1,1/2,2/3,3/4,4/5} \draw[ph] (b\b) -- (b\c);
  \foreach \b/\c in {5/6,6/7,7/8} \draw[ord] (b\b) -- (b\c);
  \foreach \b in {0,...,8} \node[cmp] (c\b) at (\b,0) {$\b$};
  \foreach \b in {9,10}    \node[mnt] (c\b) at (\b,0) {$\b$};
  \foreach \b/\c in {0/1,1/2,2/3,3/4,4/5,5/6,6/7,7/8,8/9} \draw[ph] (c\b) -- (c\c);
  \draw[ord] (c9) -- (c10);
  \draw[rep] (a4.south east) -- (b5.north west);
  \draw[rep] (b8.south east) -- (c9.north west);
  \node[lab,anchor=east] at (4.35,1.8) {replay: only $u_{k,1},\ldots,u_{k,4}$ can be reassigned};
  \node[lab,anchor=east] at (8.35,0.6) {replay: only $u_{k,1},\ldots,u_{k,8}$ can be reassigned};
  \draw[->,thick] (3,3.2) -- (a3.north);
  \node[lab,anchor=south west] at (3.15,2.85) {epoch $k$ opens};
\end{tikzpicture}}
\caption{The fixed-parameter runs in an epoch $k$ that opens with $3$ active requests. The box in column $m$ of
the row of penalty $\theta_{k,j}$ is the state of this run after its first $m$ phases, with active matching
$\widetilde M_{k,j}(m)$ of $u_{k,1},\ldots,u_{k,m}$, and a thin arrow is one phase. By~\eqref{eq:app-output-rule},
when $m$ requests are active, the active matching is the box in column $m$ of the row with $j=\kappa(m)$; these boxes
are shaded, and the thick arrows show how the active matching changes. A horizontal thick arrow is one ordinary
augmenting-path step. When $m-1$ is a power of two, the size level increases and the penalty is halved; the algorithm
then replays the run with the new penalty from the empty active matching (dashed boxes, which are computed but never
maintained) and installs its state after $m$ phases. Only the $m-1$ previously active requests can change their
servers, since the frozen matching $F_k$ is part of both matchings; so the replays at $m=5$ and $m=9$ cause recourse
at most $4$ and $8$. The epoch itself opens with a replay with penalty $\theta_{k,2}$ on the $3$ requests of
$\mathcal B_{k-1}$. }
\label{fig:restart}
\end{figure}
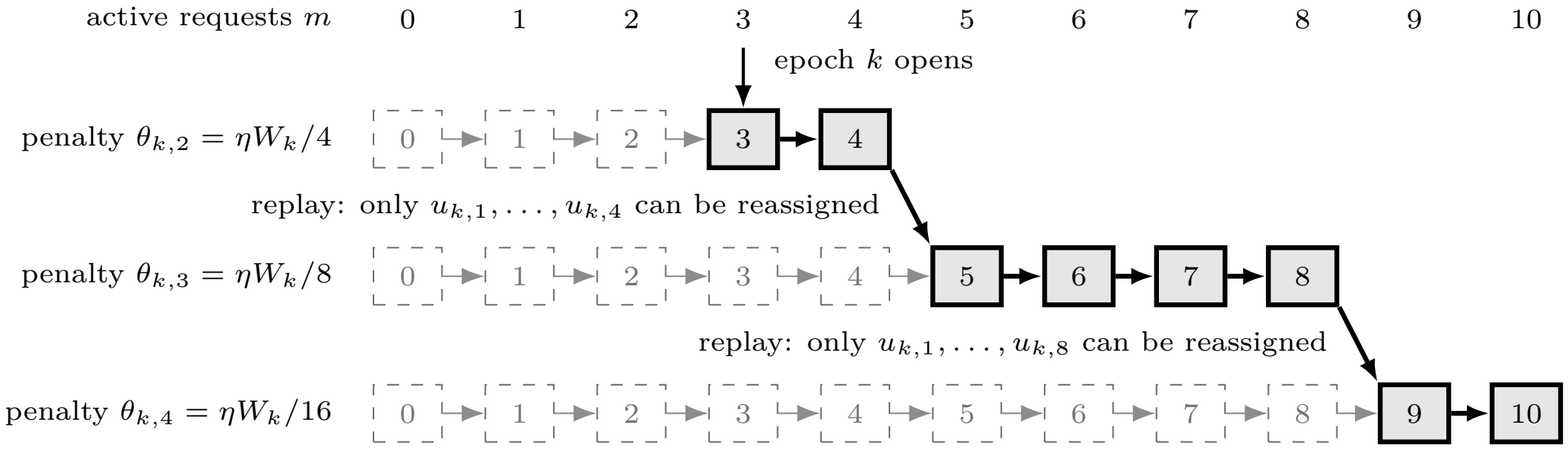

If $i$ and $i-1$ use the same epoch and
$\kappa(m_k(i))=\kappa(m_k(i-1))$, the transition from $M_{i-1}$ to $M_i$ is
one ordinary augmenting-path step of the fixed-$\theta_{k,j}$ algorithm.  If
the size level increases, the active sequence is replayed from its beginning
with the new value of $\theta_{k,j}$, and only the terminal matching and
terminal internal state are installed.  At an epoch boundary, the new active
sequence is similarly replayed from its beginning, and only its terminal state
is installed.  Any smaller size levels encountered while computing a boundary
replay are purely internal computations and never become maintained
matchings. Figure~\ref{fig:restart} illustrates this rule.

Finally, define
\begin{equation}
        J_k:=\left\lceil\log_2N_k\right\rceil.
        \label{eq:app-last-size-level}
\end{equation}
Every maintained size level in epoch $k$ lies in
$\{0,1,\ldots,J_k\}$, and
\begin{equation}
        \sum_{j=0}^{J_k}2^j
        =2^{J_k+1}-1
        <4N_k.
        \label{eq:app-geometric-level-sum}
\end{equation}

\subsection{Cost and Recourse guarantees}
\label{subsec:main-dynamic-analysis}

For a matching $F$ on old requests to the servers $\srv(F)$ and a disjoint set $U$ of active requests,
let $\OPT^F(U)$ be a minimum-cost matching of $U$ to servers outside
$\srv(F)$.  The following lemma is the structural core of the reduction.

\begin{lemma}
\label{lem:metric-freezing}
Let $F$ be any matching on a set of old requests, and let $U$ be a disjoint set
of active requests.  For every matching $O$ of all requests covered by $F$
together with the requests of $U$,
\begin{equation}
        w\bigl(\OPT^F(U)\bigr)\le w(O)+w(F).
        \label{eq:main-metric-freezing}
\end{equation}
In particular, if $O$ is an unconstrained optimum for the current prefix, then
\[
        w\bigl(\OPT^F(U)\bigr)
        \le w(\OPT)+w(F).
\]
\end{lemma}

\begin{proof}[Proof of Lemma~\ref{lem:metric-freezing}]
Consider the graph
\[
        H:=O\oplus F.
\]
Every active request $r\in U$ has degree one in $H$: it is incident to its
$O$-edge and to no $F$-edge.  Starting at $r$, follow this $O$-edge.  Whenever
the walk reaches a server covered by $F$, follow its unique $F$-edge to an old
request; from that old request, follow its unique $O$-edge.  Because every
vertex has degree at most two in $H$ and the starting vertex has degree one,
this walk is a simple alternating path and cannot enter a cycle.

The path cannot terminate at a request.  A path that starts at a request and
ends at a request has even length.  Because the first edge is an $O$-edge and
the edges alternate, its last edge would then be an $F$-edge.  An active
request has no $F$-edge, while an old request that has an $F$-edge also has an
$O$-edge and therefore is not an endpoint of $H$.  Hence the only possible
terminal vertex is a server with no incident $F$-edge.  Denote this server by $s_r$ and the alternating path by
$P_r$.  Thus $s_r$ is free with respect to $F$.

Two paths $P_r$ and $P_{r'}$ obtained from distinct active requests cannot
intersect.  If they intersected, the degree-at-most-two property would place
$r$ and $r'$ in the same path component of $H$, but the alternating parity
described above permits only one active-request endpoint in such a component.
Consequently, the paths are vertex-disjoint and their terminal servers are
distinct.  Their edges form a subset of $O\cup F$, and therefore
\begin{equation}
        \sum_{r\in U}w(P_r)\le w(O)+w(F).
        \label{eq:app-path-sum}
\end{equation}

The instance is a complete bipartite metric instance.  Hence the direct edge
$(r,s_r)$ exists and the triangle inequality along $P_r$ gives
\[
        d(r,s_r)\le w(P_r).
\]
The terminal servers $s_r$ are distinct and all lie outside $\srv(F)$, so the
edges $\{(r,s_r):r\in U\}$ form a feasible matching of $U$ to servers unused
by $F$.  It follows from~\eqref{eq:app-path-sum} that
\[
        w\bigl(\OPT^F(U)\bigr)
        \le\sum_{r\in U}d(r,s_r)
        \le\sum_{r\in U}w(P_r)
        \le w(O)+w(F).
\]
This is~\eqref{eq:main-metric-freezing}.
\end{proof}

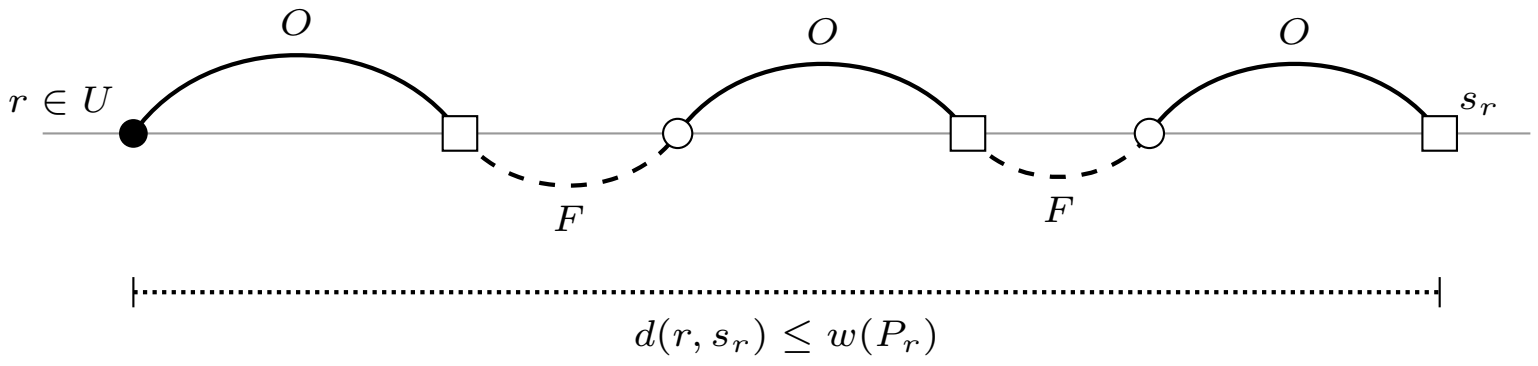
\begin{figure}[t]
\centering
\begin{tikzpicture}[x=1.2cm,y=1cm,
  srv/.style={rectangle,draw=black,fill=white,minimum size=6.5pt,inner sep=0pt},
  req/.style={circle,draw=black,fill=black,minimum size=5pt,inner sep=0pt},
  oreq/.style={circle,draw=black,fill=white,minimum size=5.5pt,inner sep=0pt}]
  \draw[black!40] (-0.5,0) -- (7.7,0);
  \draw[thick] (0,0) to[bend left=55] node[above,font=\scriptsize] {$O$} (1.8,0);
  \draw[thick] (3.0,0) to[bend left=55] node[above,font=\scriptsize] {$O$} (4.6,0);
  \draw[thick] (5.6,0) to[bend left=55] node[above,font=\scriptsize] {$O$} (7.2,0);
  \draw[thick,dashed] (1.8,0) to[bend right=55] node[below,font=\scriptsize] {$F$} (3.0,0);
  \draw[thick,dashed] (4.6,0) to[bend right=55] node[below,font=\scriptsize] {$F$} (5.6,0);
  \draw[densely dotted,thick] (0,-1.05) -- (7.2,-1.05);
  \draw (0,-0.95) -- (0,-1.15); \draw (7.2,-0.95) -- (7.2,-1.15);
  \node[font=\scriptsize,below] at (3.6,-1.1) {$d(r,s_r)\le w(P_r)$};
  \node[req] at (0,0) {};    \node[font=\scriptsize,above left] at (0,0) {$r\in U$};
  \node[srv] at (1.8,0) {};
  \node[oreq] at (3.0,0) {};
  \node[srv] at (4.6,0) {};
  \node[oreq] at (5.6,0) {};
  \node[srv] at (7.2,0) {};  \node[font=\scriptsize,above right] at (7.2,0) {$s_r$};
\end{tikzpicture}
\caption{The proof of Lemma~\ref{lem:metric-freezing}. From an active request $r\in U$, the component of
$O\oplus F$ alternates between edges of $O$ (solid) and of the frozen matching $F$ (dashed), passes through
old requests matched by $F$ (white), and ends at a server $s_r$ that is not matched by $F$. The edge
$(r,s_r)$ is available to $\OPT^F(U)$ and costs at most $w(P_r)$. }
\label{fig:freezing}
\end{figure}

Notice that Lemma~\ref{lem:metric-freezing} makes no quality assumption about
$F$.  The fact that the particular frozen checkpoint $F_k$ is cheap follows
from the epoch induction below: it was competitive when stored, and one full
scale increase occurs before it is frozen.

\begin{lemma}
\label{lem:dynamic-competitive}
For every prefix $i$,
\begin{equation}
        w(M_i)\le(1+8\eta)w(\OPT_i).
        \label{eq:main-dynamic-cost}
\end{equation}
Consequently, the choice $\eta=\varepsilon/8$ gives competitive ratio
$1+\varepsilon$.
\end{lemma}

\begin{proof}[Proof of Lemma~\ref{lem:dynamic-competitive}]
For $i<p$, both $M_i$ and $\OPT_i$ have cost zero, so the claim holds.  For
$i\ge p$, we induct on the epoch index.  In addition to the prefix guarantee,
we maintain the checkpoint invariant
\begin{equation}
        w(\overline M_h)\le(1+8\eta)W_h
        \qquad\text{for every checkpoint already stored.}
        \label{eq:app-checkpoint-cost-invariant}
\end{equation}

Consider epoch $0$.  Its frozen matching is
$F_0=\overline M_{-1}=M_{p-1}$ and has cost zero.  Fix a time $i$ at which the
epoch-$0$ rule is used, and put
\[
        m:=m_0(i),
        \qquad
        j:=\kappa(m).
\]
Since $m\le2^j$ and $\theta_{0,j}=\eta W_0/2^j$,
\begin{equation}
        m\theta_{0,j}\le\eta W_0\le\eta w(\OPT_i).
        \label{eq:app-base-additive}
\end{equation}
Lemma~\ref{lem:metric-freezing}, applied with $F_0$ and $O=\OPT_i$, gives
\[
        w\bigl(\OPT^{F_0}(U_0(i))\bigr)\le w(\OPT_i).
\]
The cost part of Theorem~\ref{thm:fixed-theta}, applied to the residual instance on $U_0(i)$ and
$S_0$, now yields
\begin{align*}
        w(M_i)
        &=w(F_0)+w\bigl(\widetilde M_{0,j}(m)\bigr)\\
        &\le t\,w\bigl(\OPT^{F_0}(U_0(i))\bigr)+m\theta_{0,j}\\
        &\le(t+\eta)w(\OPT_i)\\
        &\le(1+8\eta)w(\OPT_i).
\end{align*}
At $i=\tau_0$, the matching is stored as $\overline M_0$, and hence
$w(\overline M_0)\le(1+8\eta)W_0$.  This establishes the base case and the
first checkpoint invariant.

Now let $k\ge1$ and assume the prefix guarantee and
\eqref{eq:app-checkpoint-cost-invariant} through epoch $k-1$.  Fix a time $i$
at which the epoch-$k$ rule is used.  Since
$F_k=\overline M_{k-1}$, the checkpoint invariant and
\eqref{eq:app-scale-growth} imply
\begin{align}
        w(F_k)
        &=w(\overline M_{k-1}) \\
        &\le(1+8\eta)W_{k-1} \\
        &\le(1+8\eta)\eta W_k \\
        &\le(1+8\eta)\eta w(\OPT_i).
        \label{eq:app-frozen-cost}
\end{align}

Put $m:=m_k(i)$ and $j:=\kappa(m)$.  As in the base case,
\begin{equation}
        m\theta_{k,j}
        \le2^j\cdot\eta\frac{W_k}{2^j}
        =\eta W_k
        \le\eta w(\OPT_i).
        \label{eq:app-additive-cost}
\end{equation}
By Lemma~\ref{lem:metric-freezing},
\begin{equation}
        w\bigl(\OPT^{F_k}(U_k(i))\bigr)
        \le w(\OPT_i)+w(F_k).
        \label{eq:app-residual-opt-cost}
\end{equation}
Applying the cost part of Theorem~\ref{thm:fixed-theta} to the residual replay and using
\eqref{eq:app-additive-cost}--\eqref{eq:app-residual-opt-cost},
\begin{align*}
        w(M_i)
        &=w(F_k)+w\bigl(\widetilde M_{k,j}(m)\bigr)\\
        &\le w(F_k)
             +t\,w\bigl(\OPT^{F_k}(U_k(i))\bigr)
             +m\theta_{k,j}\\
        &\le(t+\eta)w(\OPT_i)+(1+t)w(F_k).
\end{align*}
Substituting~\eqref{eq:app-frozen-cost} and $t=1+\eta/2$ gives
\begin{align*}
        w(M_i)
        &\le
        \left(1+\frac{3\eta}{2}
        +\left(2+\frac{\eta}{2}\right)(1+8\eta)\eta\right)
        w(\OPT_i)\\
        &=\left(1+\frac{7\eta}{2}
                   +\frac{33\eta^2}{2}
                   +4\eta^3\right)w(\OPT_i)\\
        &\le(1+8\eta)w(\OPT_i),
\end{align*}
where the final inequality  holds for $0<\eta\le\eps/8$.  Thus the prefix
statement holds throughout epoch $k$.  At time $\tau_k$, the current matching
is stored as $\overline M_k$, so the same inequality with $i=\tau_k$ proves
\[
        w(\overline M_k)\le(1+8\eta)W_k.
\]
The checkpoint invariant is therefore preserved, completing the induction.
\end{proof}

\begin{lemma}
\label{lem:window-recourse}
For every epoch $k$,  total recourse inside an active window $U_k$ is
\begin{equation}
        \bigO\bigl(\eta^{-4}N_k\log(n)\bigr).
        \label{eq:main-window-recourse}
\end{equation}
\end{lemma}

\begin{proof}
We charge to window $U_k$ three kinds of actual update: ordinary
fixed-parameter augmentations executed while epoch $k$ is current, matching
replacements caused by a size-level increase in epoch $k$, and, when $k<K$,
the matching replacement that opens epoch $k+1$.  These classes are disjoint
and every noninitial update belongs to exactly one class.

\paragraph{Ordinary augmentations.} 
For $k\in\{0,1,\ldots,K\}$ and $j\in\{0,1,\ldots,J_k\}$, let
$\mathcal I_{k,j}$ be the set of arrival indices $i$ such that
\begin{enumerate}
    \item the epoch-$k$ rule is used immediately before and immediately after
          processing $r_i$;
    \item $\kappa(m_k(i-1))=\kappa(m_k(i))=j$; and
    \item the transition from $M_{i-1}$ to $M_i$ is therefore one ordinary
          augmentation of the fixed-$\theta_{k,j}$ simulation.
\end{enumerate}
Define
\begin{equation}
        R^{\RM}_{k,j}:=\sum_{i\in\mathcal I_{k,j}}\rec_i.
        \label{eq:app-rm-recourse}
\end{equation}
If $\mathcal I_{k,j}=\varnothing$, this quantity is zero.  Otherwise let
\begin{equation}
        i_{k,j}:=\max\mathcal I_{k,j},
        \qquad
        m_{k,j}:=m_k(i_{k,j}).
        \label{eq:app-last-index-level}
\end{equation}
The ordinary augmentations counted in $R^{\RM}_{k,j}$ are a subset of the
first $m_{k,j}$ phases of the fixed-$\theta_{k,j}$ run defining
$\widetilde M_{k,j}(m_{k,j})$.  The actual state at the beginning of each such
augmentation is exactly the corresponding replay state, because the terminal
matching and terminal dual state were installed at the last restart.  Since
all per-phase recourse values are nonnegative, Theorem~\ref{thm:fixed-theta} applied to the
entire fixed-parameter prefix gives an absolute constant $C_{\RM}$ such that
\begin{equation}
\begin{split}
        \theta_{k,j}R^{\RM}_{k,j}
        \le C_{\RM}\eta^{-2}L_n
        \bigl(&t\,w(\OPT^{F_k}(U_k(i_{k,j})))\\
              &+m_{k,j}\theta_{k,j}\bigr).
\end{split}
        \label{eq:app-theorem31-recourse}
\end{equation}

The index $i_{k,j}$ is strictly before the next epoch boundary, because the
boundary-triggering request is processed directly under the new epoch.
Hence~\eqref{eq:app-scale-range} applies.  For $k\ge1$,
Lemma~\ref{lem:metric-freezing} and~\eqref{eq:app-frozen-cost} give
\begin{align*}
        w(\OPT^{F_k}(U_k(i_{k,j})))
        &\le w(\OPT_{i_{k,j}})+w(F_k)\\
        &<\frac{W_k}{\eta}+(1+8\eta)\eta W_k\\
        &\le2\frac{W_k}{\eta}.
\end{align*}
The same inequality holds for $k=0$ because $w(F_0)=0$.  Furthermore,
\[
        m_{k,j}\theta_{k,j}\le\eta W_k\le\frac{W_k}{\eta}.
\]
Since $t\le17/16$,~\eqref{eq:app-theorem31-recourse} implies
\begin{equation}
        \theta_{k,j}R^{\RM}_{k,j}
        \le4C_{\RM}\eta^{-3}W_kL_n.
        \label{eq:app-weighted-rm}
\end{equation}
Substituting $\theta_{k,j}=\eta W_k/2^j$ yields
\begin{equation}
        R^{\RM}_{k,j}
        \le4C_{\RM}\eta^{-4}2^jL_n.
        \label{eq:app-rm-level-bound}
\end{equation}
Summing over the formal range $j=0,1,\ldots,J_k$ and using
\eqref{eq:app-geometric-level-sum},
\begin{equation}
        \sum_{j=0}^{J_k}R^{\RM}_{k,j}
        \le16C_{\RM}\eta^{-4}N_kL_n.
        \label{eq:app-rm-window-bound}
\end{equation}

\paragraph{Size-level replacements.} 
A size-level increase from $j$ to $j+1$ occurs when the active size changes
from $2^j$ to $2^j+1$.  Immediately before the replacement, the maintained
active matching is $\widetilde M_{k,j}(2^j)$; immediately afterward, it is
$\widetilde M_{k,j+1}(2^j+1)$.  The frozen matching is unchanged.  Therefore
only the $2^j$ previously active requests can contribute to the replacement
recourse, and the charge is at most $2^j$.  If an epoch opens with more than
one active request, smaller size levels are used only inside the computational
replay and are never installed.  Thus the total recourse of all size-level
replacements in epoch $k$ is at most
\begin{equation}
        \sum_{j=0}^{J_k-1}2^j
        <2^{J_k}
        \le2N_k.
        \label{eq:app-size-replacement-bound}
\end{equation}

\paragraph{Epoch-boundary replacement.} 
Consider the boundary $\tau_{k+1}$, where $k<K$.  Immediately before this
boundary, the maintained matching agrees with
$F_k=\overline M_{k-1}$ on $R_{\tau_{k-1}}$.  Immediately after the boundary,
the new maintained matching agrees with
$F_{k+1}=\overline M_k$ on $R_{\tau_k}$.  By
Lemma~\ref{lem:app-checkpoint-nesting}, $\overline M_k$ extends
$\overline M_{k-1}$.  Hence no request in $R_{\tau_{k-1}}$ changes assignment
at the boundary.  Every old request that can change belongs to
\[
        \mathcal B_{k-1}
        \cup
        \bigl(\mathcal B_k\setminus\{r_{\tau_{k+1}}\}\bigr),
\]
whose cardinality is at most $N_k$.  Therefore the boundary replacement
charged to $U_k$ has recourse at most
\begin{equation}
        R^{\mathrm{bdry}}_k\le N_k.
        \label{eq:app-boundary-bound}
\end{equation}

Combining~\eqref{eq:app-rm-window-bound},
\eqref{eq:app-size-replacement-bound}, and
\eqref{eq:app-boundary-bound}, the total recourse charged to $U_k$ is at most
\begin{equation}
        16C_{\RM}\eta^{-4}N_kL_n+3N_k
        =O\bigl(\eta^{-4}N_k\log(2n)\bigr).
        \label{eq:app-one-window-total}
\end{equation}
\end{proof}

Note that the lemma above bounds three types of recourse inside an active window - augmentations during epoch $k$, replacements
caused by size-level increases, and the replacement that opens epoch $k+1$.

Finally, summing~\eqref{eq:app-one-window-total} over all windows and using
\eqref{eq:app-window-sum} gives
\begin{align*}
        \sum_{i=1}^{n}\rec_i
        &\le
        16C_{\RM}\eta^{-4}L_n\sum_{k=0}^{K}N_k
        +3\sum_{k=0}^{K}N_k\\
        &\le32C_{\RM}\eta^{-4}nL_n+6n\\
        &=O\bigl(\eta^{-4}n\log(2n)\bigr).
\end{align*}
Together with Lemma~\ref{lem:dynamic-competitive} and the choice
$\eta=\varepsilon/8$, this completes the proof of
Theorem~\ref{thm:main} for servers at pairwise distinct points; Section~\ref{subsec:appendix-coinciding} extends it to arbitrary server locations.

\subsection{Servers at coinciding points}

\label{subsec:appendix-coinciding}
The assumption that servers occupy pairwise distinct points is used only in the line analysis of Section~\ref{sec:rrm-recourse-analysis}, in the proofs of Lemmas~\ref{lem:search-interval} and~\ref{lem:cumulative} and in the bookkeeping of zero-length anchors built on them. We remove it by a perturbation that is chosen once the first positive optimum is known.

\begin{lemma}\label{lem:coinciding}
Theorem~\ref{thm:main} holds for arbitrary server locations on the line.
\end{lemma}

\begin{proof}
Let $\mathcal A$ denote the algorithm of Section~\ref{sec:remove-theta} with accuracy $\eps/3$ in place of $\eps$, which requires pairwise distinct server points. The algorithm $\mathcal A'$ for arbitrary server locations processes the arrivals $i<p$ as in the zero-cost prefix of Section~\ref{subsec:appendix-formal-epochs}, with no recourse. At arrival $p$, it sets $W=w(\OPT_p)>0$ and defines perturbed server locations as follows. Let $g$ be the minimum distance between two distinct points that carry servers ($g=\infty$ if all servers are located at one point), and let
\[
        \xi=\min\left\{\frac{\eps W}{9n^2},\ \frac{g}{2n}\right\}.
\]
If $b\ge1$ servers are located at a point $x$, numbered $1,\ldots,b$ in a fixed numbering of $S$, the $c$th of them is moved to $x+(c-1)\xi$. Since $(b-1)\xi<g/2$, the perturbed points are pairwise distinct, and every server moves by at most $n\xi$. Let $d'$ be the perturbed metric and $w'$ the corresponding cost. For every matching $N$ of a prefix $R_i$, we have $|w'(N)-w(N)|\le n\cdot n\xi\le\eps W/9$.

From arrival $p$ on, $\mathcal A'$ outputs the matching that $\mathcal A$ maintains on the perturbed instance after the same arrivals, with the same server identities. At arrival $p$, $\mathcal A$ is run internally on $r_1,\ldots,r_p$; this is possible because $\mathcal A$ is deterministic and its matchings depend only on the perturbed locations and the prefix. The switch at arrival $p$ causes recourse at most $p-1$, and from then on the recourse of $\mathcal A'$ equals that of $\mathcal A$, which is $O(\eps^{-4}n\log n)$ in total. For $i\ge p$, let $\OPT'_i$ be an optimal matching of $R_i$ under $d'$. Using $W\le w(\OPT_i)$ and $1+\eps/3\le2$,
\begin{align*}
    w(M_i)&\le w'(M_i)+\frac{\eps W}{9}\le\Bigl(1+\frac{\eps}{3}\Bigr)w'(\OPT'_i)+\frac{\eps W}{9}\\
    &\le\Bigl(1+\frac{\eps}{3}\Bigr)\Bigl(w(\OPT_i)+\frac{\eps W}{9}\Bigr)+\frac{\eps W}{9}
    \le(1+\eps)\,w(\OPT_i),
\end{align*}
where the third inequality uses $w'(\OPT'_i)\le w'(\OPT_i)\le w(\OPT_i)+\eps W/9$.
\end{proof}

\section{\texorpdfstring{$\Omega(n)$}{Omega(n)} Recourse Necessary for Exact Optimality}
\label{sec:lower-bound}
\begin{proposition}
\label{prop:exact-optimality-lb}

Fix an integer $m\ge 1$ and a parameter $0<\eta<1/2$.  There is an instance of online minimum-cost matching on the line with $m$ requests and $m+1$ servers such that the following hold after every prefix $k\le m$.
\begin{enumerate}[(a)]
    \item The optimum matching is unique.
    \item Its cost is
    \[
        \OPT_k = k(1-\eta).
    \]
    \item When request $k$ arrives, the unique optimum changes the assignment of each of the previous $k-1$ requests.
\end{enumerate}
Consequently, every online algorithm that maintains an exactly optimal matching after each arrival incurs
\[
    \sum_{k=2}^m (k-1) = \frac{m(m-1)}{2}
\]
total recourse on this instance.  Thus exact optimality can require $\Omega(m)$ amortized recourse.
\end{proposition}

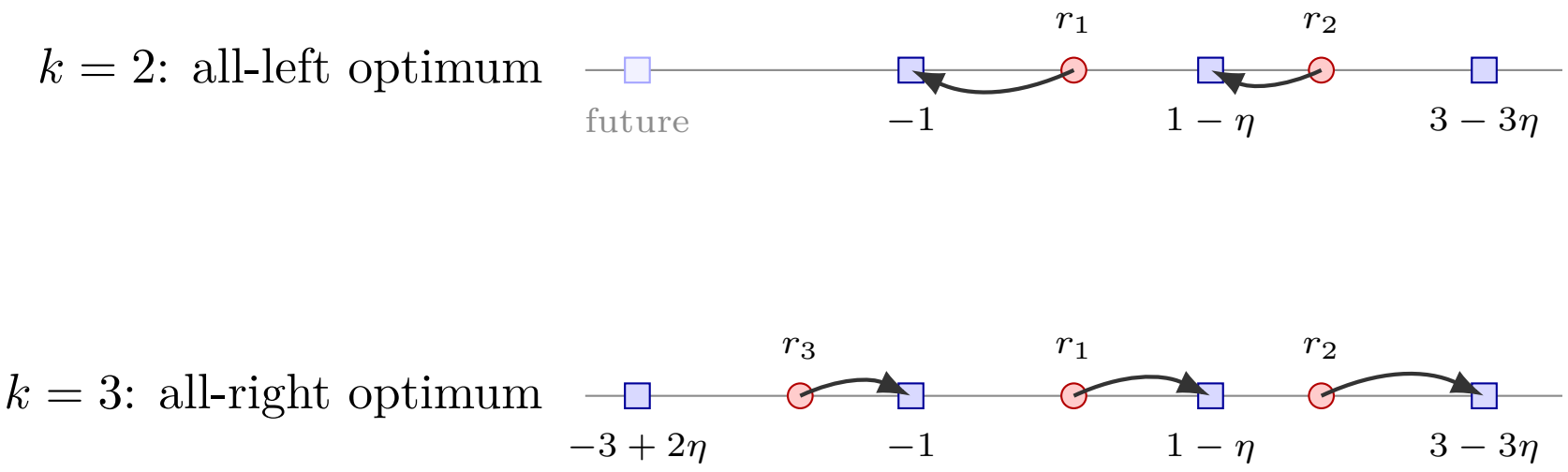
\begin{figure}[ht]
\centering
\begin{tikzpicture}[x=1.15cm,y=1cm,>=Latex]
    \def\e{0.16}
    \tikzset{
        server/.style={rectangle,draw=blue!60!black,fill=blue!15,minimum size=5pt,inner sep=1pt},
        request/.style={circle,draw=red!70!black,fill=red!20,minimum size=5pt,inner sep=1pt},
        optedge/.style={->,thick,black!80},
        faded/.style={black!45}
    }

    \coordinate (L1a) at ({-3+2*\e},1.25);
    \coordinate (L0a) at (-1,1.25);
    \coordinate (R0a) at ({1-\e},1.25);
    \coordinate (R1a) at ({3-3*\e},1.25);
    \coordinate (r1a) at (0,1.25);
    \coordinate (r2a) at ({2-3*\e},1.25);

    \coordinate (L1b) at ({-3+2*\e},-1.05);
    \coordinate (L0b) at (-1,-1.05);
    \coordinate (R0b) at ({1-\e},-1.05);
    \coordinate (R1b) at ({3-3*\e},-1.05);
    \coordinate (r3b) at ({-2+2*\e},-1.05);
    \coordinate (r1b) at (0,-1.05);
    \coordinate (r2b) at ({2-3*\e},-1.05);

    \node[anchor=east] at (-3.15,1.25) {$k=2$: all-left optimum};
    \draw[faded] (-3.0,1.25)--(3.0,1.25);
    \foreach \p/\lab in {L0a/$-1$,R0a/$1-\eta$,R1a/$3-3\eta$}{
        \node[server] at (\p) {};
        \node[below=4pt] at (\p) {\scriptsize \lab};
    }
    \foreach \p/\lab in {r1a/$r_1$,r2a/$r_2$}{
        \node[request] at (\p) {};
        \node[above=4pt] at (\p) {\scriptsize \lab};
    }
    \draw[optedge,bend left=25] (r1a) to (L0a);
    \draw[optedge,bend left=25] (r2a) to (R0a);
    \node[server,draw=blue!35,fill=blue!5] at (L1a) {};
    \node[below=4pt,black!45] at (L1a) {\scriptsize future};

    \node[anchor=east] at (-3.15,-1.05) {$k=3$: all-right optimum};
    \draw[faded] (-3.0,-1.05)--(3.0,-1.05);
    \foreach \p/\lab in {L1b/$-3+2\eta$,L0b/$-1$,R0b/$1-\eta$,R1b/$3-3\eta$}{
        \node[server] at (\p) {};
        \node[below=4pt] at (\p) {\scriptsize \lab};
    }
    \foreach \p/\lab in {r3b/$r_3$,r1b/$r_1$,r2b/$r_2$}{
        \node[request] at (\p) {};
        \node[above=4pt] at (\p) {\scriptsize \lab};
    }
    \draw[optedge,bend left=25] (r3b) to (L0b);
    \draw[optedge,bend left=25] (r1b) to (R0b);
    \draw[optedge,bend left=25] (r2b) to (R1b);

\end{tikzpicture}
\caption{The first nontrivial flip.  Servers are blue squares and requests are red circles.  At $k=2$ the optimum is all-left; after $r_3$ arrives, the unique optimum is all-right, so both old requests $r_1,r_2$ are reassigned.  The drawing uses a fixed numerical value of $\eta$ only for visualization.}
\label{fig:first-flip}
\end{figure}

\begin{proof}
Let
\[
    a=\left\lfloor \frac{m-1}{2}\right\rfloor,
    \qquad
    b=\left\lceil \frac{m-1}{2}\right\rceil .
\]
Place servers on the left of the origin at
\[
    \ell_j=-1-j(2-2\eta),
    \qquad j=0,1,\ldots,a,
\]
and servers on the right at
\[
    s_j=(2j+1)(1-\eta),
    \qquad j=0,1,\ldots,b.
\]
Thus there are $(a+1)+(b+1)=m+1$ servers.  The first right server is $s_0=1-\eta$, and consecutive servers on either side are separated by $2-2\eta$.

The requests arrive alternately to the right and to the left.  Set
\[
    r_1=0.
\]
For $p\ge 1$, the $p$th right request is
\[
    r_{2p}=s_{p-1}+(1-2\eta),
\]
whenever $2p\le m$.  Hence $r_{2p}$ lies between $s_{p-1}$ and $s_p$, with
\[
    |r_{2p}-s_{p-1}|=1-2\eta,
    \qquad
    |r_{2p}-s_p|=1.
\]
Similarly, the $p$th left request is
\[
    r_{2p+1}=\ell_{p-1}-(1-2\eta),
\]
whenever $2p+1\le m$.  Hence $r_{2p+1}$ lies between $\ell_p$ and $\ell_{p-1}$, with
\[
    |r_{2p+1}-\ell_p|=1,
    \qquad
    |r_{2p+1}-\ell_{p-1}|=1-2\eta .
\]
The first few requests are therefore
\[
    r_1=0,
    \qquad
    r_2=2-3\eta,
    \qquad
    r_3=-2+2\eta,
    \qquad
    r_4=4-5\eta,
    \ldots .
\]

Fix a prefix $k$.  Let
\[
    a_k=\left\lfloor \frac{k-1}{2}\right\rfloor,
    \qquad
    b_k=\left\lceil \frac{k-1}{2}\right\rceil .
\]
The $k$ requests lie one per gap between the following $k+1$ consecutive active servers:
\[
    \ell_{a_k}<\ell_{a_k-1}<\cdots<\ell_0<s_0<s_1<\cdots<s_{b_k}.
\]
Denote these active servers by
\[
    u_0<u_1<\cdots<u_k,
\]
and denote the $k$ requests in increasing order by
\[
    q_1<q_2<\cdots<q_k.
\]
Thus $q_j\in(u_{j-1},u_j)$ for each $j$.

We first characterize the optimum matching of the prefix.  By the usual uncrossing property of minimum-cost matching on the line, some optimum matches the requests and chosen servers in sorted order; we rule out unsorted optima below.  Suppose a sorted matching sends $q_j$ to server $u_{h_j}$, where we extend the indexing of the server sequence to include the inactive servers outside the active block whenever they exist.  The indices $h_1<\cdots<h_k$ are strictly increasing.

We claim that, in an optimum, $h_j\in\{j-1,j\}$ for every $j$.  Indeed, if $h_j\ge j+1$ for some $j$, let $j_0$ be the first such index.  Shift the matched servers of $q_{j_0},q_{j_0+1},\ldots,q_k$ one position to the left.  This preserves sortedness and decreases every edge length in that suffix, since all those servers lie to the right of their requests.  This contradicts optimality.  Symmetrically, if $h_j\le j-2$ for some $j$, let $j_0$ be the last such index and shift the matched servers of $q_1,\ldots,q_{j_0}$ one position to the right.  Sortedness is preserved and every edge in that prefix gets shorter.  This is again a contradiction.

Therefore every optimal sorted matching is determined by one index $h\in\{0,1,\ldots,k\}$: the requests $q_1,\ldots,q_h$ are matched to their left servers, and the requests $q_{h+1},\ldots,q_k$ are matched to their right servers.  Let this matching be $M_k^h$.  In particular,
\[
    M_k^R:=M_k^0
    \quad\text{matches every request to its right server,}
\]
and
\[
    M_k^L:=M_k^k
    \quad\text{matches every request to its left server.}
\]
For $q_j$, define
\[
    L_j=|q_j-u_{j-1}|,
    \qquad
    R_j=|q_j-u_j|,
    \qquad
    d_j=L_j-R_j .
\]
Then
\begin{equation}
    w(M_k^h)=w(M_k^R)+\sum_{j=1}^h d_j .
    \label{eq:lb-cost-h}
\end{equation}

The values $d_j$ are especially simple.  From left to right, the left-side requests contribute $2\eta$, the central request contributes $\eta$, and the right-side requests contribute $-2\eta$.  Hence the sequence $(d_1,\ldots,d_k)$ is
\begin{equation}
    \underbrace{2\eta,\ldots,2\eta}_{a_k\text{ times}},
    \quad
    \eta,
    \quad
    \underbrace{-2\eta,\ldots,-2\eta}_{b_k\text{ times}} .
    \label{eq:lb-d-sequence}
\end{equation}

If $k$ is odd, then $a_k=b_k$.  Every nonempty prefix sum of~\eqref{eq:lb-d-sequence} is strictly positive.  By~\eqref{eq:lb-cost-h}, the unique minimizer is $h=0$, so the unique sorted optimum is $M_k^R$.  Its cost is
\[
    a_k(1-2\eta)+(1-\eta)+a_k
    = k(1-\eta).
\]
If $k$ is even, then $b_k=a_k+1$.  The full sum of~\eqref{eq:lb-d-sequence} is $-\eta$, while every proper prefix sum is larger.  Thus the unique minimizer is $h=k$, so the unique sorted optimum is $M_k^L$.  Its cost is again
\[
    k(1-\eta).
\]

It remains to exclude an unsorted optimum. Suppose such a matching existed. Uncrossing adjacent inversions never increases cost and preserves the selected server set. It would therefore produce the unique sorted optimum found above. Write its servers, in sorted order, as $v_1<\cdots<v_k$.

Consider the last swap in an adjacent-inversion sorting sequence. Immediately before this swap, $q_j$ is assigned to $v_{j+1}$ and $q_{j+1}$ to $v_j$ for some $j$; afterwards the matching is the sorted optimum. For $x<x'$ and $a<a'$, the decrease in cost from uncrossing these two pairs is
\[
    |x-a'|+|x'-a|-|x-a|-|x'-a'|=2\,\bigl|[x,x']\cap[a,a']\bigr|,
\]
where the absolute value on the intersection denotes interval length. In the all-left optimum, $v_{j+1}=u_j$ and $q_j<v_{j+1}<q_{j+1}$; in the all-right optimum, $v_j=u_j$ and $q_j<v_j<q_{j+1}$. Thus $[q_j,q_{j+1}]$ and $[v_j,v_{j+1}]$ overlap in positive length in either case. The final swap strictly decreases cost, contradicting optimality of the matching before it. Hence the sorted optimum is also the unique optimum among all matchings, with the claimed cost $\OPT_k=k(1-\eta)$.

It remains to count recourse.  When $k$ increases by one, the parity of $k$ changes.  Hence the unique optimum switches from $M_{k-1}^R$ to $M_k^L$, or from $M_{k-1}^L$ to $M_k^R$.  For every old request, its two adjacent active servers are unchanged; only the new request and one new outer server have been added.  Thus every one of the previous $k-1$ requests changes from its right server to its left server, or vice versa.  The recourse incurred at phase $k$ is therefore exactly $k-1$.

Summing over all phases gives
\[
    \sum_{k=2}^m (k-1)=\frac{m(m-1)}{2},
\]
as claimed.
\end{proof}

\begin{remark}[The improvement gained by the flip is tiny]
The same construction also explains why approximation slack removes the obstruction.  At phase $k$, one can keep the previous optimum and match the new request to the newly exposed outer server.  This uses no reassignment at that phase and has cost
\[
    \OPT_{k-1}+1
    =(k-1)(1-\eta)+1
    =k(1-\eta)+\eta
    =\OPT_k+\eta .
\]
Thus the long alternating-chain flip saves only an additive $\eta$, while it reassigns $k-1$ old requests.  The ratio of this no-flip matching to the optimum is
\[
    \frac{\OPT_k+\eta}{\OPT_k}
    =1+\frac{\eta}{k(1-\eta)}
    \le 1+\frac{\eta}{1-\eta}.
\]
By taking $\eta$ sufficiently small, the no-flip matching is $(1+\gamma)$-approximate for any prescribed constant $\gamma>0$.  The lower bound is therefore a lower bound against exact optimality, not against near-optimality.
\end{remark}

\begin{remark}[Equal numbers of requests and servers]
The construction has $m$ requests and $m+1$ servers. Let $f$ be the unique server left unmatched by the optimum after phase $m$, and append a request at $f$. Extending the preceding optimum by this zero-cost edge gives a matching of cost $\OPT_m$. Conversely, removing the last request from any matching of the extended instance leaves a feasible matching of the first $m$ requests, of cost at least $\OPT_m$. All costs are nonnegative, so the extended optimum has cost exactly $\OPT_m$.

In any extended optimum, the old requests must therefore attain their unique optimal matching, and the last request must have cost zero. Since server coordinates are distinct, it must use $f$. Thus the extended optimum is unique and this final arrival requires no reassignment. The preceding $m$ arrivals already force $m(m-1)/2=\Omega(m^2)$ total recourse, giving $\Omega(m)$ amortized recourse over all $m+1$ arrivals.
\end{remark}

\bibliography{references}

\end{document}